\documentclass{article}
\usepackage{graphicx} 
\usepackage{physics}
\usepackage{amsmath}
\usepackage{booktabs}
\usepackage{subcaption}
\usepackage{tabularx}
\usepackage{booktabs}
\usepackage{placeins}
\usepackage[round,authoryear]{natbib}
\usepackage{amssymb}
\usepackage[hidelinks,linktoc=all]{hyperref}

\title{In-flight calibration of the Asteroid Framing Camera of the ESA Hera Mission}
\author{
  \normalsize Shumpei Nakahara\textsuperscript{1},
  Koki Yumoto\textsuperscript{2,3}\\
  \normalsize Jean-Baptiste Vincent\textsuperscript{4},
  Ivano Bertini\textsuperscript{5}\\
  \normalsize Barbara Frulio\textsuperscript{5},
  Marco Mallardo\textsuperscript{5}\\
  \normalsize Davide Banzi\textsuperscript{8},
  Riccardo Lasagni Manghi\textsuperscript{8,9},
  Val\'ery Lainey\textsuperscript{10}\\
  \normalsize Frank Preusker\textsuperscript{4},
  Carolyn M. Ernst\textsuperscript{13},
  Olivier S. Barnouin\textsuperscript{13}\\
  \normalsize G\'abor Kov\'acs\textsuperscript{7},
  Michael K\"uppers\textsuperscript{6}\\
  \normalsize Patrick Michel\textsuperscript{11,12},
  Seiji Sugita\textsuperscript{1}\\[1em]
  \begin{minipage}{0.95\textwidth}
    \footnotesize
    \raggedright
    \textsuperscript{1}Department of Earth and Planetary Science,
    Graduate School of Science, The University of Tokyo,
    Tokyo 113-0033, Japan.\\[3pt]
    \textsuperscript{2}LIRA, Observatoire de Paris,
    Universit\'e PSL, Sorbonne Universit\'e,
    Universit\'e Paris Cit\'e, CY Cergy Paris Universit\'e,
    CNRS, 92195 Meudon, France.\\[3pt]
    \textsuperscript{3}Institute of Space and Astronautical Science,
    Japan Aerospace Exploration Agency,
    Sagamihara, Kanagawa 252-5210, Japan.\\[3pt]
    \textsuperscript{4}Institute of Space Research,
    German Aerospace Center (DLR),
    12489 Berlin, Germany.\\[3pt]
    \textsuperscript{5}Department of Science and Technology,
    University of Naples ``Parthenope'',
    Centro Direzionale Site C4,
    80143 Naples, Italy.\\[3pt]
    \textsuperscript{6}European Space Agency (ESA),
    European Space Astronomy Centre (ESAC),
   28692 Villanueva de la Cañada, Madrid, Spain.\\[3pt]
    \textsuperscript{7}Department of Mechatronics, Optics
    and Mechanical Engineering Informatics,
    Faculty of Mechanical Engineering,
    Budapest University of Technology and Economics,
    H-1111 Budapest, Hungary.\\[3pt]
    \textsuperscript{8}Department of Industrial Engineering,
    Alma Mater Studiorum -- University of Bologna,
    Forl\`i, Italy.\\[3pt]
    \textsuperscript{9}Interdepartmental Centre for Industrial
    Aerospace Research (CIRI Aerospace),
    Alma Mater Studiorum -- University of Bologna,
    Forl\`i, Italy.\\[3pt]
    \textsuperscript{10}LTE, Observatoire de Paris,
    Universit\'e PSL, Sorbonne Universit\'e,
    Universit\'e de Lille, LNE, CNRS,
    75014 Paris, France.\\[3pt]
    \textsuperscript{11}Universit\'e C\^ote d'Azur,
    Observatoire de la C\^ote d'Azur,
    CNRS, Laboratoire Lagrange,
    06304 Nice, France.\\[3pt]
    \textsuperscript{12}Department of Systems Innovation,
    School of Engineering, The University of Tokyo,
    Tokyo, Japan.\\[3pt]
    \textsuperscript{13}Johns Hopkins University
    Applied Physics Laboratory,
    Laurel, MD, USA.
  \end{minipage}
}

\date{November 27, 2026}

\begin{document}

\maketitle
\begin{abstract}
Hera is an ESA mission investigating the binary asteroid system (65803) Didymos-Dimorphos following NASA's DART impact. The Asteroid Framing Cameras (AFCs), part of the mission's core payload, are two imagers that support navigation and scientific activities. During the first six months of Hera's cruise phase, the AFCs observed a variety of targets. Using the obtained data, we conducted in-flight calibration for reliable scientific observations. Within this dataset, no significant changes in the AFC detector and optical characteristics were detected relative to the ground-based calibrations. More specifically, detector bias was stable ($17 \pm 1.3$ DN), and dark current was negligible ($<0.1$ DN) for short-exposure ($<200$ ms) observations. The detector response was confirmed to be highly linear (deviation from linearity $<3\%$ up to 2000 DN) and updated radiometric and geometric calibration parameters were derived from stellar, planetary, and lunar observations. Updated geometric calibration can reproduce star positions with residuals below 0.3 pixels. The PSF, ghost features, hot pixels, and detector noise characteristics were quantitatively characterized, enabling improved image correction and performance assessment. These results demonstrate that the AFCs can observe albedo and reflectance with errors $<7.5\%$. Furthermore, using in-flight stellar observations, we evaluated the debris-detection limit. We show that, with a 5-s exposure, stars as faint as 10th magnitude can be reliably detected without significant confusion with background stars. This sensitivity will allow the AFCs to detect impact fragments with the same properties as Dimorphos down to 1 m in diameter from a distance of 1000 km.
\end{abstract}
\newpage
\tableofcontents
\newpage

\section{Introduction}
The European Space Agency’s (ESA) Hera mission aims to explore the binary asteroid system Didymos–Dimorphos. The primary objective of the mission is to investigate the consequences of the kinetic impact performed by NASA’s Double Asteroid Redirection Test (DART) spacecraft on Dimorphos in September 2022, and to understand the mechanisms of momentum transfer resulting from this impact \citep{Michel2022}. The Hera spacecraft was launched from the Kennedy Space Center in October 2024, performed a Mars flyby in March 2025, and arrived in the Didymos system in early November 2026.\\

The Asteroid Framing Cameras (AFCs) are an imaging instrument onboard the Hera spacecraft, serving as a core payload for both navigation and scientific observations. The AFCs are designed to acquire images essential for shape reconstruction, morphological analysis, and albedo mapping of asteroid surfaces. The instrument operates primarily in the visible wavelength range with panchromatic sensitivity, enabling observations with high spatial resolution. The AFC system consists of two identical units, AFC1 and AFC2, mounted in the same direction to ensure redundancy \citep{Vincent2026}. \\

Since the acquired images are used for both spacecraft navigation and scientific analysis, high reliability is required in terms of both geometric and radiometric accuracy. Therefore, precise calibration is essential to convert the recorded image data (Digital Numbers; DN) into physical quantities such as radiance or reflectance.\\

Prior to launch, extensive ground calibration of the AFC was conducted, providing a detailed characterization of its fundamental detector and optical properties, including bias and dark current, flat-field response, radiometric response, linearity, and geometric distortion \citep{Vincent2026}. However, post-launch in-flight calibration and image-quality assessment are also necessary to verify instrument performance under actual operational conditions and ensure reliable scientific observations. In-flight calibration has been performed for numerous optical camera systems, contributing to the development of a wide range of calibration methods. Examples relevant to small-body exploration include Hayabusa2's optical navigation cameras \citep{Tatsumi2019}, Rosetta's OSIRIS and Navigation Cameras \citep{Tubiana2015,Statella2017}, the OSIRIS-REx OCAMS and TAGCAMS instruments \citep{Golish2020,Bos2020}, DART's Didymos Reconnaissance and Asteroid Camera \citep{Ernst2024}, LICIACube's LUKE camera \citep{Lolachi2025}, and Lucy's L'Ralph instrument \citep{Simon2025}. The in-flight calibration presented here builds on the AFC ground-calibration results by verifying instrument performance in space and providing calibration information directly applicable to scientific observations.\\

The purpose of this study is to verify the in-flight performance of the AFCs, ensure their readiness for proximity observations of the asteroids, and provide the calibration parameters necessary for scientific analysis of the acquired data. To this end, we analyze images obtained during the first six months of cruise, including observations of standard stars such as Vega, the Earth–Moon system, Mars, Deimos, and Phobos. These targets provide complementary constraints on different aspects of the instrument performance. Point sources are particularly suitable for evaluating geometric distortion, alignment, and the point spread function (PSF), whereas planetary targets provide information on radiometric response over extended and spatially resolved scenes. The dataset is also used to evaluate detector bias, dark current, linearity, hot pixels, and image artifacts, including ghost images and a distinctive noise pattern that we refer to as ``Up--Down noise''.\\

Furthermore, as part of the in-flight calibration campaign, we evaluated the AFCs' detection limit for dim light sources, in preparation for observations of debris around Didymos and Dimorphos. Impact ejecta ejected into space by the DART impact may remain in the vicinity of the binary system \citep{Langner2024,Langner2025}. Quantifying the detection limit for such impact debris is important for both science observations and spacecraft safety during Hera’s approach. The detection limit was evaluated by comparing the measured signals and noise characteristics in the AFC images with the positions and magnitudes of stars listed in the Gaia catalog.\\

This paper is organized as follows. Section \ref{sec:observation} presents the in-flight observational datasets used in this study. Section \ref{sec:result} provides the results of the calibration analysis. Section \ref{sec:detection} evaluates the detection limits under realistic observational conditions and discusses the detection performance of the AFCs.

\FloatBarrier
\section{In-flight calibration observations}
\label{sec:observation}
In this section, we summarize the observations and engineering data used for the in-flight calibration of the AFC cameras. We begin with the Earth and Moon observations and the acquisition of bias and dark frames. The subsequent subsections cover standard-star and star-field observations for assessing the detector response, point spread function, and geometric calibration, followed by Mars flyby observations for evaluating the radiometric performance. Finally, we summarize the sensor temperatures.

\subsection{Earth and Moon observations}
\label{sec:earth_moon}
\begin{figure}[htbp]
    \centering
    \includegraphics[width=0.8\linewidth]{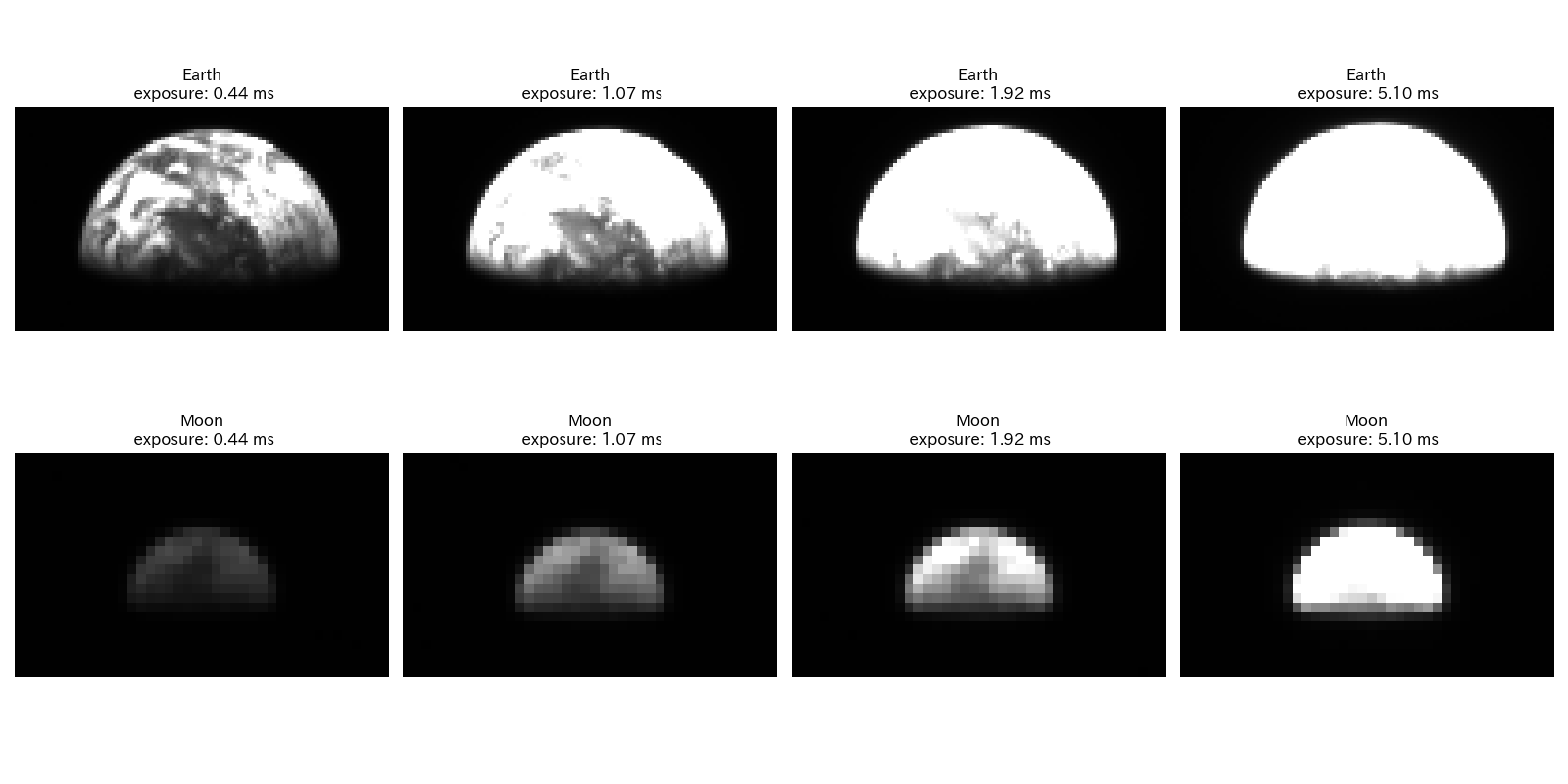}
    \caption{Representative images of the Earth–Moon system acquired with AFC at four different exposure times: 0.436 ms, 1.073 ms, 1.921 ms, and 5.103 ms (from left to right).}
    \label{fig:earth_moon}
\end{figure}

During the initial observations with AFC1, the Earth and the Moon were imaged in three consecutive imaging sequences under nearly identical field-of-view conditions. In these initial observations, three exposure settings were used: 0.000416 s (44 images), 0.001358 s (36 images), and 0.002434 s (20 images). The observation geometry and representative images are shown in Fig.~\ref{fig:earth_moon}.\\

Subsequently, additional observations were conducted to verify the detector linearity. In these observations, a set consisting of four exposure times (0.000436 s, 0.001073 s, 0.001921 s, and 0.005103 s) was employed. For the linearity verification, observations of the Earth and the Moon were acquired while intentionally shifting the field-of-view position. As a result, 9 sets (36 images in total) were acquired with AFC1, and 18 sets (72 images in total) were acquired with AFC2.

\subsection{Bias and dark frames}
\label{sec:bias_dark}
Bias frames were acquired using the shortest exposure time permitted by the camera (0.224 ms). These observations were performed only under conditions in which no bright objects were present within the field of view (FoV), and bias frames were obtained exclusively during observation opportunities satisfying this constraint. For AFC1, 40 bias frames were acquired in October 2024, 105 frames in January 2025, and 55 frames in February 2025, resulting in a total of 200 bias exposures. For AFC2, five bias frames were acquired in February 2025. 
Dark frames were acquired under multiple exposure conditions. For AFC1, 419 dark frames were obtained in October 2024 with an exposure time of 4 s, followed by three frames acquired in December 2024 with an exposure time of 1 s. In addition, 110 dark frames were acquired in February 2025 over an exposure-time range of 0.01–4 s. For AFC2, 109 dark frames were acquired in February 2025 over the same exposure-time range of 0.01–4 s.

\subsection{Standard stars}
\label{sec:standard_stars}
To evaluate the camera linearity and the point spread function (PSF), observations including the standard star Vega ($\alpha$ Lyrae) within the FoV were acquired. For the Vega observations, five exposure times (8.073, 12.103, 15.922, 19.952, and 23.983 ms) were employed, and nine sets of images were obtained for each exposure time with both AFC1 and AFC2. In addition, on November 7, 2024, supplementary observations were performed at an exposure time of 9.982 ms, yielding 27 images for each of AFC1 and AFC2. These datasets were used to verify the instrument response over a wide dynamic range and to quantitatively evaluate the PSF shape.\\

In addition, star field observations centered on bright stars were conducted. Fields around $\delta$ Canis Majoris (Wezen) and $\alpha$ Tauri (Aldebaran) were observed, and image data were acquired with both AFC1 and AFC2.

\begin{table*}[htbp]
\centering
\caption{Summary of stellar observations used for AFC calibration.}
\label{tab:stellar_observations}

\small
\renewcommand{\arraystretch}{1.15}

\hspace*{-3.0cm}
\begin{tabular}{
p{5.2cm}
p{3.0cm}
p{2.3cm}
p{3.0cm}
p{3.7cm}
}
\toprule
\textbf{Purpose} &
\textbf{Target} &
\textbf{Observation date} &
\textbf{Exposure time [s]} &
\textbf{Sets / Frames} \\
\midrule

Linearity \& PSF evaluation &
Vega ($\alpha$ Lyrae) &
25 Oct 2024 &
0.008073, 0.012103, 0.015922, 0.019952, 0.023983 &
9 sets per exposure time (45 frames total) \\

Linearity \& PSF evaluation &
Vega ($\alpha$ Lyrae) &
7 Nov 2024 &
0.009982 &
27 frames per camera  \\

Alignment \& distortion calibration &
$\delta$ CMa (Wezen) &
29 Oct 2024 &
0.5, 1.0, 1.5 &
9 sets per exposure time (27 frames total) \\

Alignment \& distortion calibration &
$\alpha$ Tau (Aldebaran) &
10 Nov 2024 &
0.5, 1.0, 1.5 &
9 sets per exposure time (27 frames total)  \\

\bottomrule
\end{tabular}
\end{table*}

\subsection{Star fields}
Observations of multiple star fields were conducted to evaluate geometric calibration, which includes both the alignment errors of each AFC relative to the spacecraft coordinate system and the optical distortion of the AFCs. 
To achieve these objectives, star fields centered on bright stars were observed under multiple exposure conditions, ensuring reliable detection of stellar images within the same FoV. The exposure times were set to range from 0.5 to 1.5 s in order to cover a suitable range of stellar magnitudes.\\

First, a star field centered on $\delta$ Canis Majoris (Wezen) was observed on October 29, 2024. Three exposure times (0.5, 1.0, and 1.5 s) were used. For each exposure time, nine sets of images were acquired, resulting in a total of 27 images for each of AFC1 and AFC2.
In addition, a star field centered on $\alpha$ Tauri (Aldebaran) was observed on November 10, 2024 following the same observational scheme. The exposure times were again set to 0.5, 1.0, and 1.5 s, with nine sets acquired for each exposure time, yielding a total of 27 images for each of AFC1 and AFC2.\\

These star field observations were used to detect and cross-match stellar image positions, enabling the evaluation of relative camera alignment errors and the characterization of optical distortion patterns within the FoV.

\subsection{Mars flyby}
The Mars flyby phase was designated as a critical operational phase for verifying the basic functionality of the instrument and the executability of command sequences under strict timing constraints. In addition to validating observation operations, this phase enabled verification and refinement of the end-to-end data processing chain, from telemetry packet decoding to the generation of calibrated FITS products. Through this process, it was confirmed that all information required for scientific analysis was correctly recorded in the image headers.\\

The first observations of a planetary surface with AFC1 were successfully acquired during this phase, including images in which the Martian surface fully occupied the instrument FoV. These datasets are essential for the evaluation and validation of instrument performance. In particular, they primarily support radiometric calibration, while also providing data relevant to the assessment of geometric distortion characteristics and to scientific investigations of the far side of Deimos. All Mars flyby observations were conducted exclusively with AFC1; no corresponding observations were performed with AFC2.\\

 In the approach phase, Mars was imaged from large distances. Subsequently, the spacecraft attitude was adjusted to track Deimos. At closest approach, Deimos was observed against the background of Mars under conditions in which the spacecraft–Deimos distance was less than 1000 km.
Following the flyby phase, observations of the Martian surface were resumed. Thereafter, imaging attempts targeting Phobos were conducted, and Phobos was detected as a faint crescent-shaped object.

\begin{figure*}[htbp]
    \centering

    \begin{tabular}{@{}cc@{}}
        \includegraphics[width=0.46\textwidth]
        {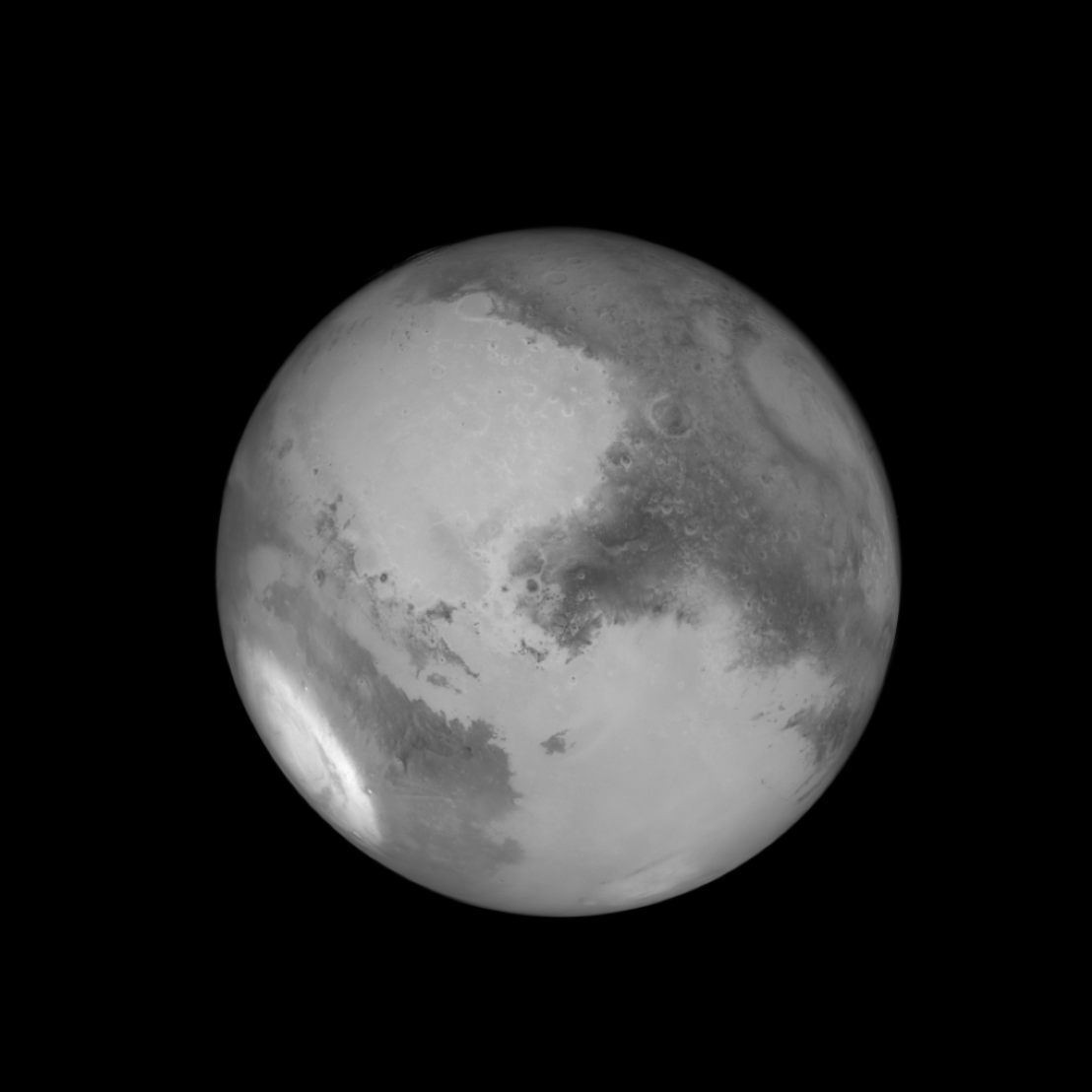}
        &
        \includegraphics[width=0.46\textwidth]
        {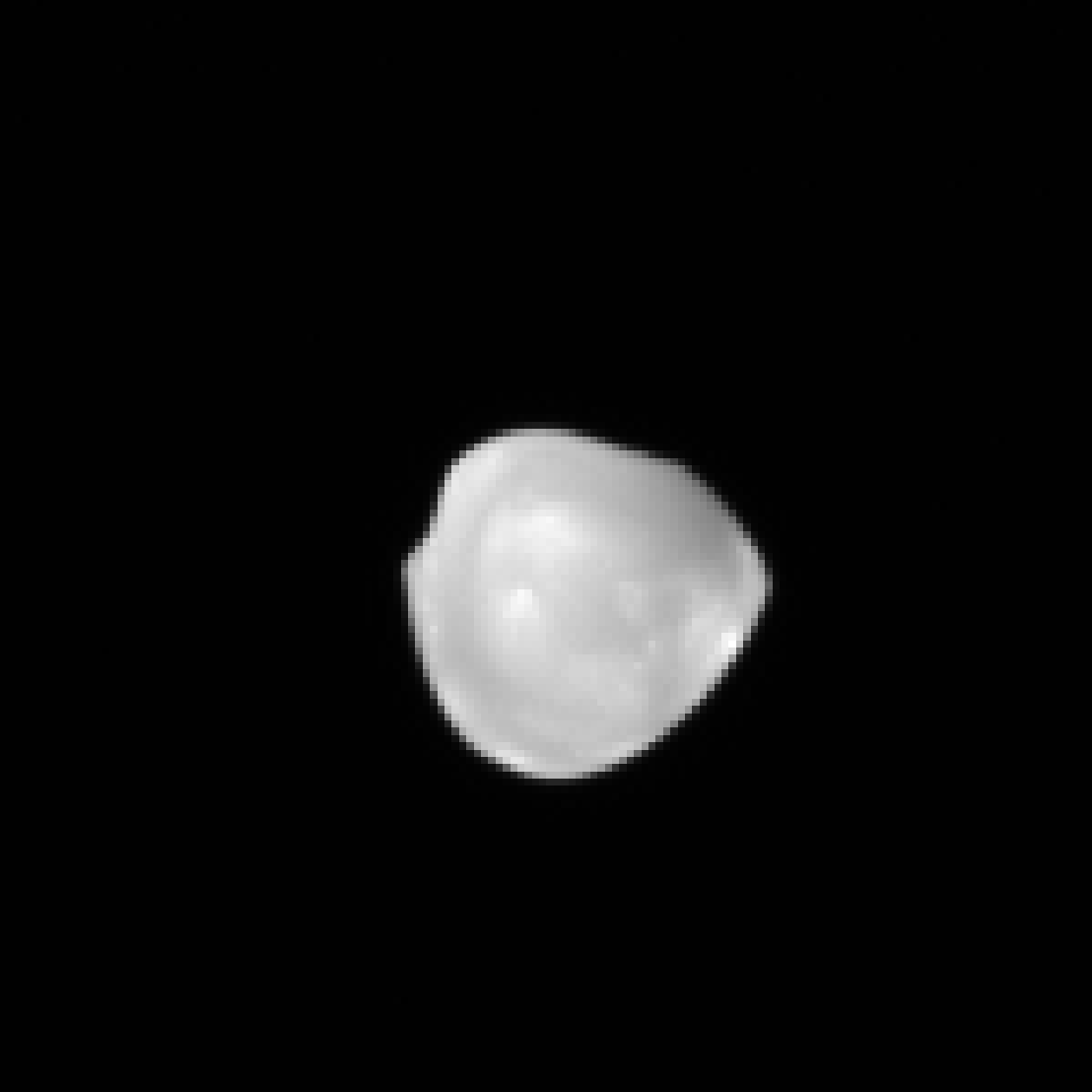}
        \\
        \textbf{(a)} Mars
        &
        \textbf{(b)} Deimos
        \\[1.0em]

        \includegraphics[width=0.46\textwidth]
        {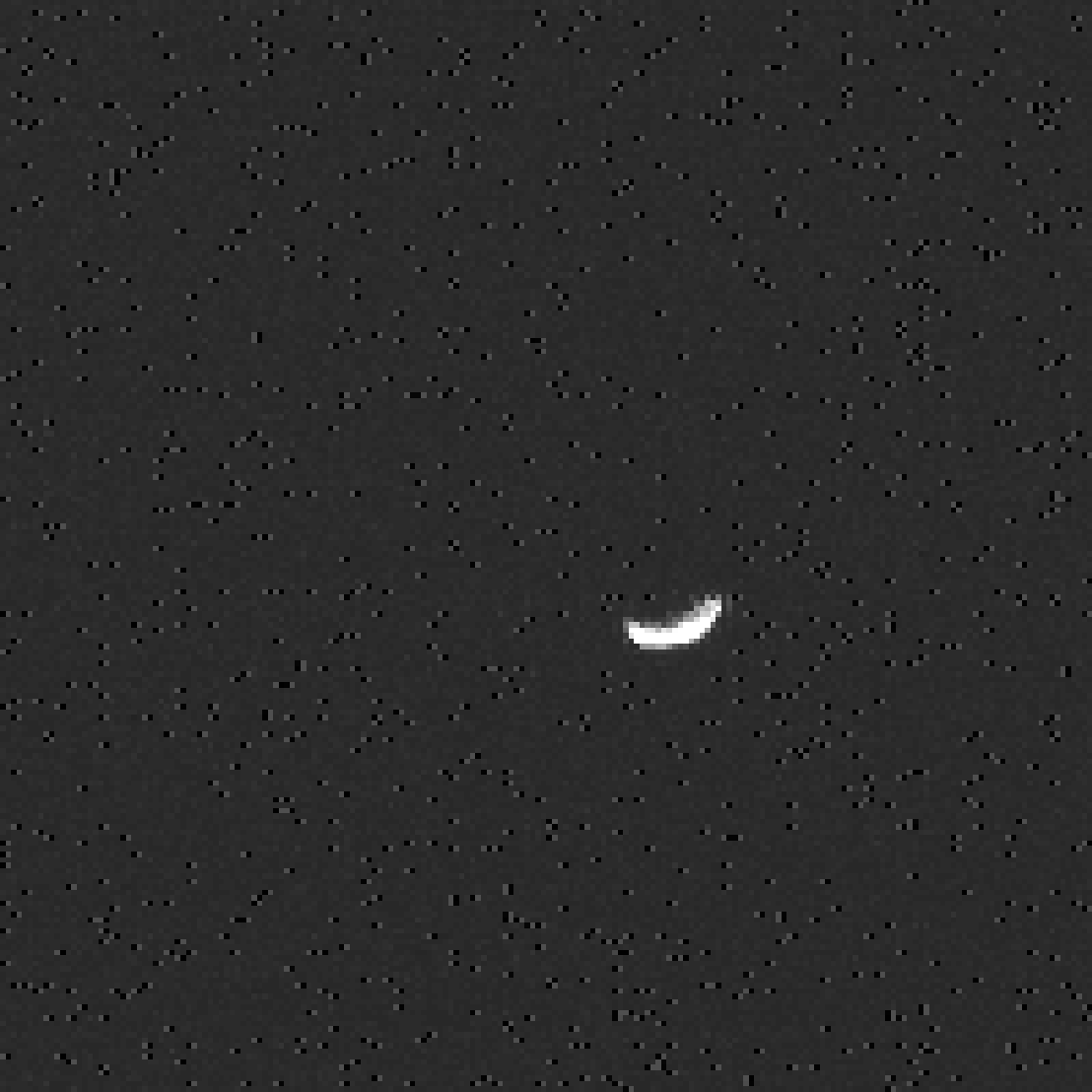}
        &
        \includegraphics[width=0.46\textwidth]
        {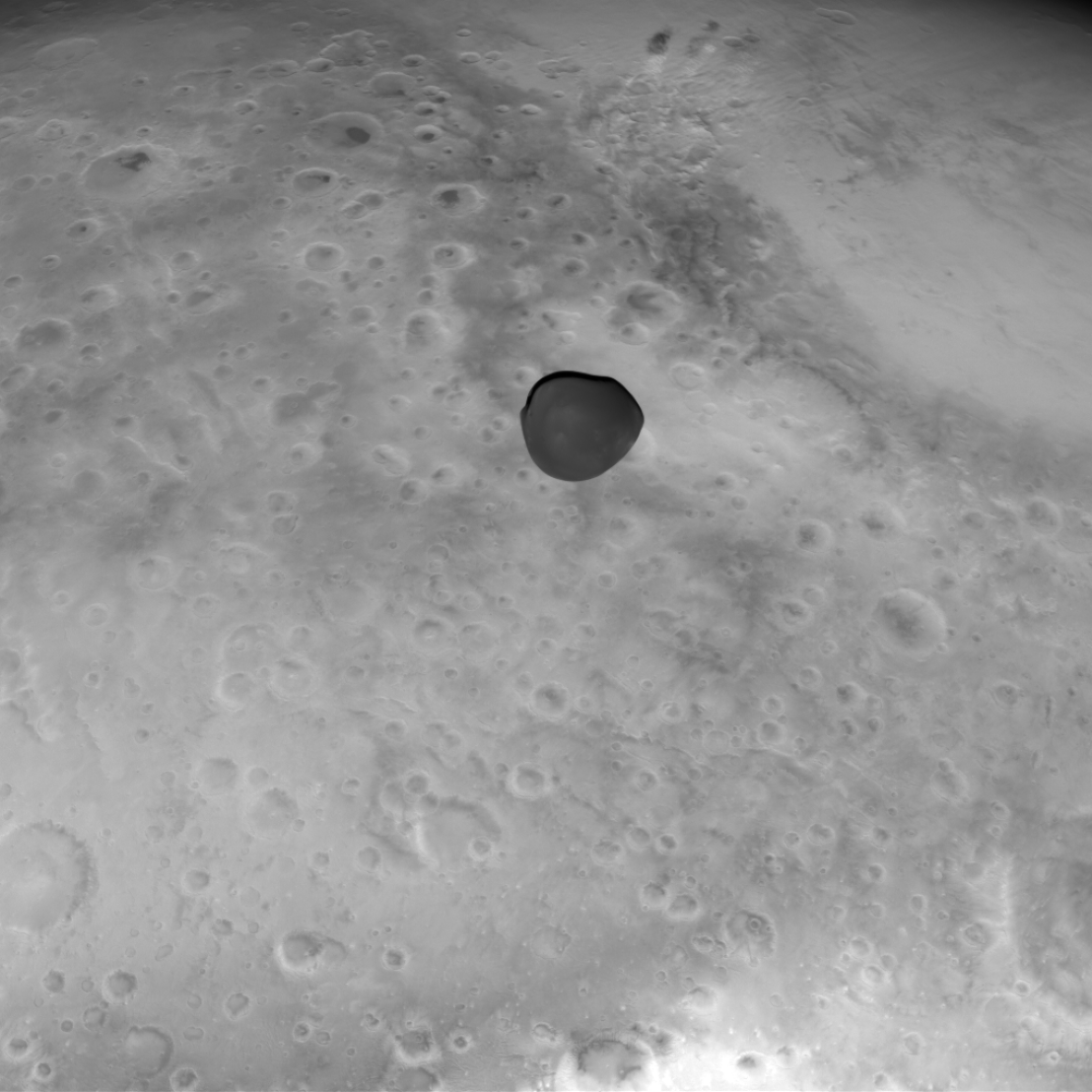}
        \\
        \textbf{(c)} Phobos
        &
        \textbf{(d)} Deimos observed in front of Mars
    \end{tabular}

    \caption{
        Representative AFC1 images acquired during the Mars flyby:
        (a) Mars, (b) Deimos, (c) Phobos, and (d) Deimos observed
        against the Martian disk near closest approach.
    }
    \label{fig:mars_flyby_images}
\end{figure*}

\begin{table}[htbp]
\centering
\caption{Summary of Mars and Martian moon observations with the AFC.}
\label{tab:mars_observations}

\small
\renewcommand{\arraystretch}{1.15}

\begin{tabular}{
p{3.6cm}
p{3.5cm}
p{1.6cm}
p{3.0cm}
}
\toprule
\textbf{Observation phase} &
\textbf{Target} &
\textbf{Number of images} &
\textbf{Remarks} \\
\midrule

Mars approach &
Mars &
78 &
-- \\

&
Mars (full FoV) &
10 &
Martian surface fully fills the FoV \\

Deimos tracking &
Deimos &
42 &
-- \\

Mars flyby &
Deimos in front of Mars &
7 &
Observed against the Martian background \\

High-resolution Mars imaging &
Mars &
45 &
-- \\

Phobos observation &
Phobos &
14 &
Detected as a faint crescent \\

\bottomrule
\end{tabular}
\end{table}

\subsection{Sensor temperature}
The sensor temperature at the time of image acquisition is a critical parameter for noise correction, particularly for estimating the dark current level. In each AFC camera, the temperature is measured at the CMOS detector. Accurate and continuous temperature monitoring is also required to ensure the safe operation of the instrument.\\

\begin{figure}[htbp]
    \centering
    \includegraphics[width=0.50\linewidth]
    {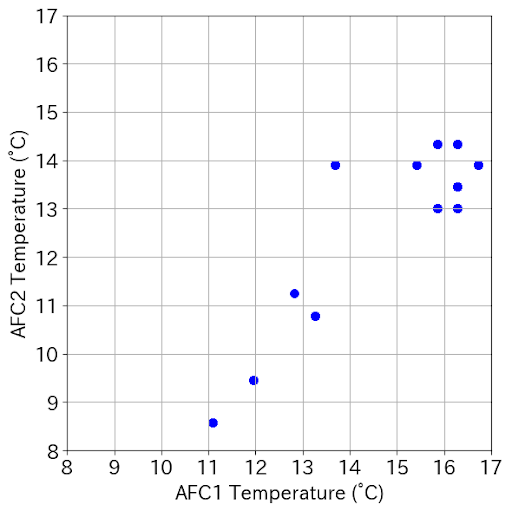}
    \caption{
        Relationship between the CMOS detector temperatures of AFC1
        and AFC2. Because the temperatures recorded in the FITS
        headers are discretized, each plotted point may represent
        multiple images acquired at the same recorded temperature.
    }
    \label{fig:afc_temperature_relationship}
\end{figure}

The CMOS detector temperatures were obtained from the FITS image headers. In this section, we investigate the relationships among the temperature measurements for AFC1 and AFC2 using data acquired from launch through the Mars flyby. The resulting relationship is shown in Fig.~\ref{fig:afc_temperature_relationship}.\\

The mean CMOS detector temperatures were $15.2 \pm 1.4\,^{\circ}\mathrm{C}$ for AFC1 and $12.7 \pm 1.9\,^{\circ}\mathrm{C}$ for AFC2, where the uncertainties represent the standard deviations. The detector and camera-housing temperatures exhibited an approximately proportional relationship. The relatively small temperature variations indicate similar thermal conditions across the analyzed observations acquired from launch through the Mars flyby, supporting the consistency of the radiometric calibration within this dataset.

\FloatBarrier
\section{Calibration results}
\label{sec:result}
In this section, we discuss the results of our in-flight calibrations. More specifically, we discuss geometric calibration in section \ref{sec:geometric}, bad pixels in section \ref{sec:bad}, bias stability in section \ref{sec:bias}, dark current in section \ref{sec:dark}, linearity in section \ref{sec:linearity}, point spread function in section \ref{sec:psf}, radiometric calibration in section \ref{sec:radiometric},  noise and ghost features in section \ref{sec:noise_ghost} and an assessment of the overall accuracy of I/F measurements in section \ref{sec:assessment}.

\FloatBarrier
\subsection{Geometric calibration}
\label{sec:geometric}

Geometric calibration is required for establishing the relationship between image coordinates and viewing directions in physical space, enabling asteroid surface features to be mapped accurately. The optical distortion of the AFCs was found to be small during ground-based calibration, showing that most morphologic analyses will not be influenced greatly \citep{Vincent2026}. However, certain types of analyses, such as shape modeling, co-registration with data from other instruments, and optical navigation, would require high-precision geometric calibration. For this purpose, post-launch images of star fields, the Moon, and planets offer much better data for geometric calibration. The correction accounts for camera alignment errors, represented by translation and rotation, as well as optical distortion. In the following, we discuss our geometric calibration based on the method described by \citet{Owen2011}.\\

\begin{figure}[htbp]
    \centering
    \includegraphics[width=0.90\linewidth]
    {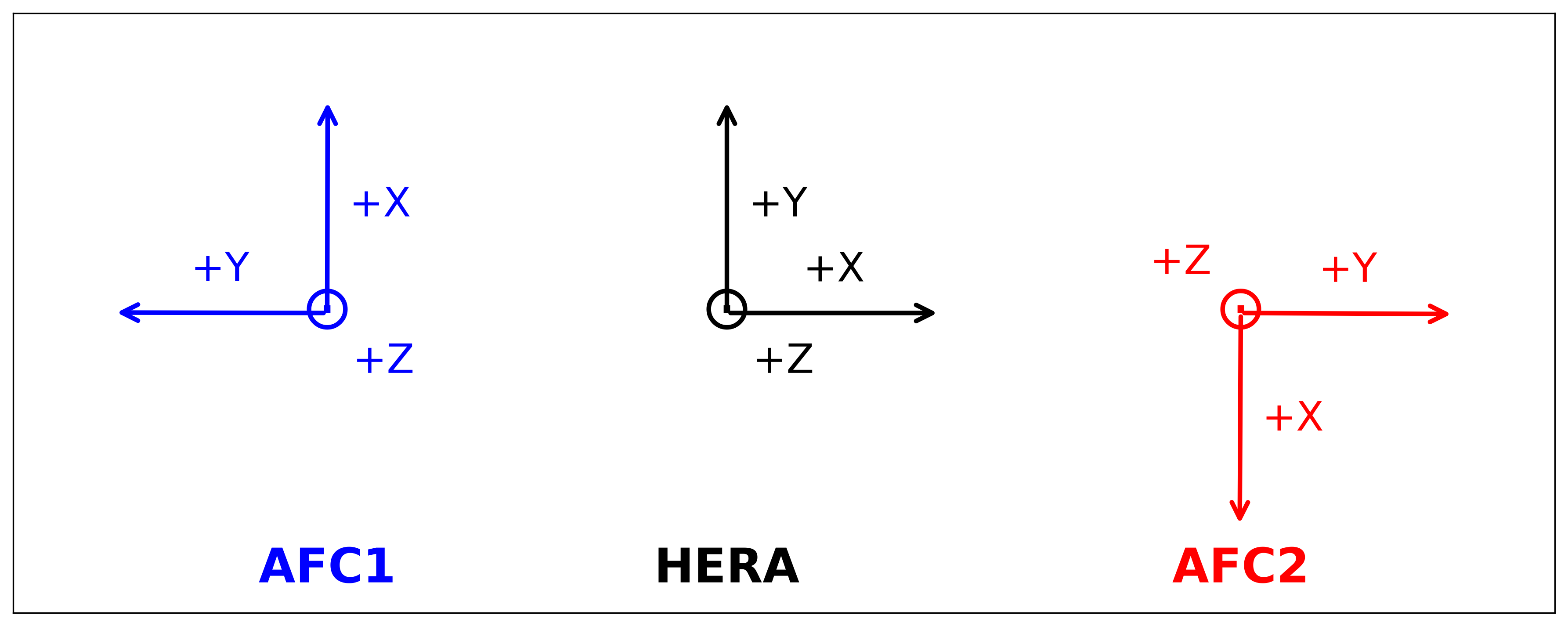}
    \caption{
    Orientations of the AFC1 (blue) and AFC2 (red) coordinate frames
    relative to the spacecraft frame (black), computed using
    \texttt{hera\_v17.hlp5.tf}.
    The axes are projected onto the spacecraft XY plane, viewed
    from the +Z side, with $\odot$ indicating an approximately
    out-of-page +Z direction.
    The origins are separated for clarity and do not represent
    the physical mounting positions.
    }
    \label{fig:image_coordinate}
\end{figure}

The camera coordinate frames are defined with +Z along each camera boresight and +X and +Y in the image plane. As shown in Fig.~\ref{fig:image_coordinate}, the +X and +Y axes of AFC1 point approximately along the spacecraft +Y and -X directions, respectively, whereas those of AFC2 point approximately along the spacecraft -Y and +X directions. The transverse axes of the two cameras therefore differ by approximately $180^\circ$, while both boresights point approximately along the spacecraft +Z axis. These orientations were computed using the draft SPICE frame kernel \texttt{hera\_v17.hlp5.tf}.\\

First, stellar directions are transformed into the camera coordinate frame using the spacecraft attitude. For a direction vector $(X,Y,Z)$, with $Z$ along the optical axis, the ideal detector coordinates are given by
\begin{equation}
    x = x_c + \frac{f}{p}\frac{X}{Z},
    \qquad
    y = y_c + \frac{f}{p}\frac{Y}{Z},
\end{equation}
where $f$ is the effective focal length, $p = 10\,\mu\mathrm{m}$ ($0.01\,\mathrm{mm}$) is the detector pixel size, and $(x_c, y_c)$ is the principal point.\\

A translational offset produces a common displacement of the predicted stellar positions across the FoV. It is represented by two parameters, $t_x$ and $t_y$, describing the displacement along the directions of rows and columns of the detector array. Such an offset can arise, to first order, from a difference between the assumed and actual camera pointing directions.\\

An angular offset about the optical axis produces a rotation of the stellar pattern in the detector plane. For a rotation angle $\phi$, the rotated coordinates relative to the principal point are: 
\begin{equation}
    \begin{pmatrix}
        u_r \\ v_r
    \end{pmatrix}
    =
    \begin{pmatrix}
        \cos\phi & -\sin\phi \\
        \sin\phi &  \cos\phi
    \end{pmatrix}
    \begin{pmatrix}
        x-x_c \\ y-y_c
    \end{pmatrix}.
\end{equation}

Optical distortion introduces position-dependent departures from the ideal projection. Radial distortion changes the distance of a stellar image from the distortion center, while non-radial components describe additional asymmetric displacements.
These effects are represented by correction functions
$\Delta x_{\mathrm{dist}}$ and $\Delta y_{\mathrm{dist}}$.
A general mapping that includes all three components can
therefore be written as
\begin{equation}
    \begin{aligned}
        x_{\mathrm{model}}
        &= x_c + u_r + t_x
        + \Delta x_{\mathrm{dist}}(u_r,v_r), \\
        y_{\mathrm{model}}
        &= y_c + v_r + t_y
        + \Delta y_{\mathrm{dist}}(u_r,v_r).
    \end{aligned}
\end{equation}
The functional form and coordinate convention of the distortion correction are specified by the adopted calibration model.\\

We optimized the geometric calibration parameters to minimize the difference between stellar positions measured by AFCs and the predicted positions of stars in the Gaia catalog \citep{Vallenari2023}. We conducted this optimization process in three steps. In the first step, we fitted a two-dimensional Gaussian to each stellar image on the CMOS sensor and adopted the fitted centroid as its measured position. We then used the Gaia catalog coordinates and observation times to predict the image position of each star with the geometric model. Finally, we jointly fitted the focal length, rotation angle, and distortion coefficients by minimizing the differences between the predicted and measured positions.\\

More technical details of our parameter estimation method, the robustness of stellar detection, and the validation of the calibration are given in the Appendix. We also cross-checked the alignment parameters obtained using Model I, described above, against those obtained using two other models (II and III). \\

Models I and II both use Owen’s formulation \citep{Owen2011}, but express the distortion in focal-plane and pixel coordinates, respectively. For Model II, the AFC image coordinates were processed using the ARAGO software  \citep{Gramigna2026}. Despite these differences in formulation and implementation, we found that the alignment parameters obtained with Model I were broadly consistent with those of the ARAGO-based Model II \citep{Cooper2018}. More technical details of the parameter derivation are provided by \citet{Banzi2026}. Model III uses a simpler radial distortion model than Models I and II. Because of its simplicity and robustness, it is implemented in the Hera SPICE kernels. We summarize the results for AFC1 and AFC2 in Table~\ref{tab:alignment_comparison}.\\

\begin{table}[htbp]
    \centering
    \caption{Camera alignment parameters reported by the
    three teams for AFC1 and AFC2.}
    \label{tab:alignment_comparison}
    \small

    \begin{tabular}{llrrr}
        \toprule
        Camera & Parameter
        & Model I & Model II & Model III \\
        \midrule

        AFC1 & $\phi$ [deg]
        & $+0.1267$ & $+0.125$ & $+0.12$ \\
        & $t_x$ [pix]
        & $+23.930$ & $+24.015$ & $+24.09$ \\
        & $t_x$ [deg]
        & $+0.12903$ & $+0.12949$ & $+0.12990$ \\
        & $t_y$ [pix]
        & $-11.038$ & $-12.105$ & $-12.63$ \\
        & $t_y$ [deg]
        & $-0.05952$ & $-0.06527$ & $-0.06810$ \\

        \midrule

        AFC2 & $\phi$ [deg]
        & $+0.2909$ & $+0.294$ & $+0.28$ \\
        & $t_x$ [pix]
        & $-25.150$ & $-25.230$ & $-25.88$ \\
        & $t_x$ [deg]
        & $-0.13561$ & $-0.13604$ & $-0.13955$ \\
        & $t_y$ [pix]
        & $+7.719$ & $+8.026$ & $+7.92$ \\
        & $t_y$ [deg]
        & $+0.04162$ & $+0.04328$ & $+0.04271$ \\

        \bottomrule
    \end{tabular}
\end{table}

The three models differ in their coordinate conventions and fitted parameters.Model III uses a radial distortion formulation with the focal length and principal point fixed. Models I and II use an Owen-type distortion formulation with different sets of free parameters. The distortion terms in the Owen formulation can be expressed as
\begin{equation}
    \begin{aligned}
        \Delta x_{\mathrm{dist}}
        &= -\alpha_0 v_r r
           + \alpha_1 u_r r^2
           - \alpha_2 v_r r^3
           + \alpha_3 u_r r^4
           + \alpha_4 u_r v_r
           + \alpha_5 u_r^2, \\
        \Delta y_{\mathrm{dist}}
        &= \phantom{-}\alpha_0 u_r r
           + \alpha_1 v_r r^2
           + \alpha_2 u_r r^3
           + \alpha_3 v_r r^4
           + \alpha_4 v_r^2
           + \alpha_5 u_r v_r.
    \end{aligned}
    \label{eq:owen_comparison}
\end{equation}
Here, $u_r$ and $v_r$ are the rotated coordinates relative
to the principal point defined above, and
$r=\sqrt{u_r^2+v_r^2}$.
The reported projection and distortion parameters are listed in Table~\ref{tab:distortion_comparison}.\\

We compared the stellar position residuals with those obtained using Model II. The two-dimensional RMS residuals for AFC1 and AFC2 were 0.293 and 0.284 pixels with Model I, compared with 0.227 and 0.234 pixels with Model II, respectively. The subpixel residuals obtained with Model I are broadly consistent with those of the independent Model II solution. Together with the agreement among the alignment parameters obtained from the three models, this comparison supports the validity of Model I and the overall reliability of the AFC geometric calibration.

\begin{table}[htbp]
    \centering
    \caption{
        Projection and distortion parameters reported by the three
        teams.
    }
    \label{tab:distortion_comparison}
    \small
    \renewcommand{\arraystretch}{1.15}

    \begin{tabular}{lll}
        \toprule
        Parameter & AFC1 & AFC2 \\
        \midrule

        \multicolumn{3}{l}{
            \textit{I: Owen-type distortion model}
        } \\
        
        $f$ [mm]
        & $105.587 \pm 0.0224$
        & $105.704 \pm 0.0156$ \\

        $\alpha_0$ [pix$^{-1}$]
        & $(2.441 \pm 0.13)\times10^{-7}$
        & $(0.7656 \pm 0.09)\times10^{-7}$ \\

        $\alpha_1$ [pix$^{-2}$]
        & $(8.456 \pm 1.82)\times10^{-9}$
        & $(8.392 \pm 1.25)\times10^{-9}$ \\

        $\alpha_2$ [pix$^{-3}$]
        & $(-7.500 \pm 9.13)\times10^{-13}$
        & $(-8.300 \pm 7.63)\times10^{-13}$ \\

        $\alpha_3$ [pix$^{-4}$]
        & $(1.127 \pm 2.83)\times10^{-14}$
        & $(1.080 \pm 1.93)\times10^{-14}$ \\

        $\alpha_4$ [pix$^{-1}$]
        & $(-6.518 \pm 0.72)\times10^{-7}$
        & $(-4.933 \pm 0.55)\times10^{-7}$ \\

        $\alpha_5$ [pix$^{-1}$]
        & $(-2.470 \pm 0.69)\times10^{-7}$
        & $(2.321 \pm 0.59)\times10^{-7}$ \\
        \midrule

        \multicolumn{3}{l}{
            \textit{II: Owen-type distortion model}
        } \\
        $f$ [mm]
        & $105.515 \pm 0.001$
        & $105.636 \pm 0.001$ \\

        $\alpha_1$ [pix$^{-2}$]
        & $(1.412 \pm 0.005)\times10^{-8}$
        & $(1.389 \pm 0.006)\times10^{-8}$ \\

        $\alpha_4$ [pix$^{-1}$]
        & $(-1.84 \pm 0.12)\times10^{-7}$
        & $(8.9 \pm 1.5)\times10^{-8}$ \\

        $\alpha_5$ [pix$^{-1}$]
        & $(-5.64 \pm 0.12)\times10^{-7}$
        & $(-1.56 \pm 0.15)\times10^{-7}$ \\

        $\alpha_0$, $\alpha_2$, $\alpha_3$
        & $0$ (fixed)
        & $0$ (fixed) \\

        \midrule

        \multicolumn{3}{l}{
            \textit{III: radial distortion model}
        } \\
        $k_1$
        & $-1.28449$
        & $-0.40565$ \\

        $f_x$, $f_y$ [mm]
        & $106$ (fixed)
        & $106$ (fixed) \\

        \bottomrule
    \end{tabular}
\end{table}

\FloatBarrier

\subsection{Bad pixels}
\label{sec:bad}
Bad pixels that are consistently present across multiple images can adversely affect the detection of faint objects and precise photometric measurements. In this section, we investigate the presence of pixels that exhibit persistently high DN values across multiple images acquired in space, and classify them as hot pixels.\\

The analysis was performed separately for AFC1 and AFC2, using multiple datasets of stellar observations. The selected images cover different regions of the sky and were chosen to ensure stable background levels and low noise. The exposure times range from 0.4 ms to 5.0 s, spanning the full operational range of the AFC instrument. The hot pixels identified in this analysis are listed in Table \ref{tab:hotpixels}.\\

Two criteria were adopted for hot pixel identification. The first criterion identifies pixels that consistently exhibit signal levels exceeding 100 DN in all images. The second criterion applies to pixels that do not meet the first condition but show signal levels exceeding 100 DN in images with exposure times longer than 0.5 s.\\

Pixels satisfying the first criterion are classified as Type 1, while those satisfying only the second criterion are classified as Type 2. This classification is motivated by the distinct signal behaviors observed, as described below, where some pixels exhibit signal levels independent of exposure time, while others show a clear dependence on exposure duration.\\

\begin{figure}[htbp]
    \centering
    \includegraphics[width=0.48\linewidth]{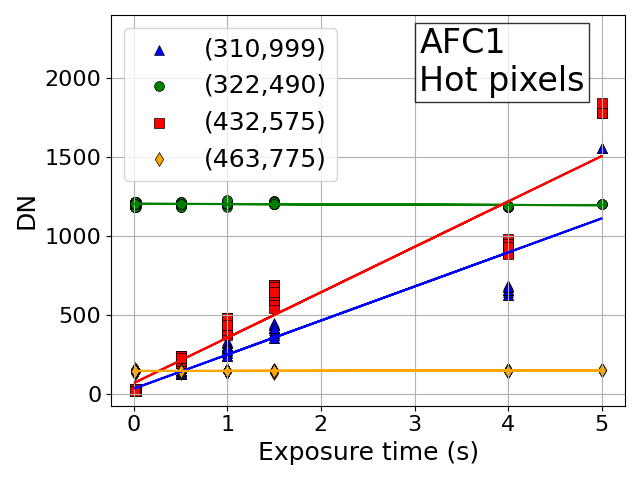}
    \hfill
    \includegraphics[width=0.48\linewidth]{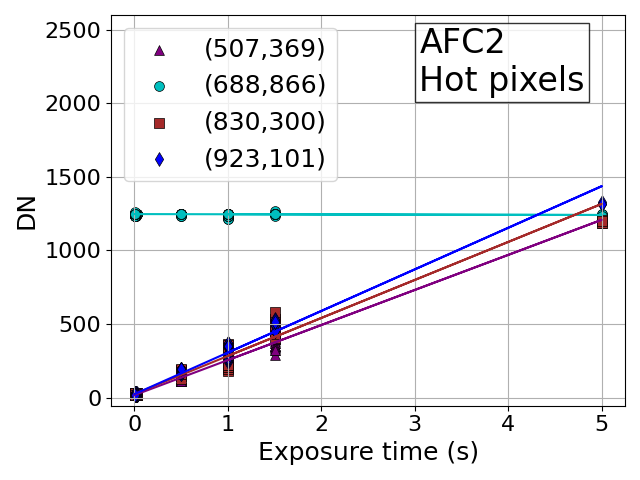}
    \caption{Exposure-time dependence of hot-pixel signals in AFC1 and AFC2. The coordinates (row, column) of hot pixels in CMOS sensors are given in the legend. }
    \label{fig:hot_pix}
\end{figure}

Representative examples of these behaviors are shown in Fig. \ref{fig:hot_pix}. A typical Type 1 hot pixel, located at pixel coordinates (322, 490) in AFC1, consistently exhibits anomalously high values of approximately 1200 DN across all images, regardless of exposure time.\\

In contrast, the pixel at (566, 213) in AFC1 shows signal levels that increase proportionally with exposure time, despite the absence of nearby bright stars. Type 2 hot pixels are characterized by such dependence of the signal on exposure time and by brightness levels that are significantly higher than those of surrounding pixels.\\

Figure \ref{fig:hot_pix} illustrates the relationship between pixel brightness and exposure time for hot pixels identified in AFC1 and AFC2. The solid lines indicate linear regression fits to the data. Two distinct populations are evident: Type 1 hot pixels, which exhibit little to no dependence on exposure time, and Type 2 hot pixels, which show an approximately linear increase in signal with exposure duration.

\begin{table}[htbp]
\centering
\caption{Hot pixels identified in AFC1 and AFC2.}
\label{tab:hotpixels}

\begin{minipage}{0.45\linewidth}
\centering
\textbf{AFC1}

\begin{tabular}{ccc}
\toprule
\textbf{Row} & \textbf{Column} & \textbf{Type} \\
\midrule
322 & 490 & 1 \\
463 & 775 & 1 \\
93  & 730 & 2 \\
310 & 999 & 2 \\
432 & 575 & 2 \\
531 & 695 & 2 \\
566 & 213 & 2 \\
645 & 516 & 2 \\
\bottomrule
\end{tabular}
\end{minipage}
\hfill
\begin{minipage}{0.45\linewidth}
\centering
\textbf{AFC2}

\begin{tabular}{ccc}
\toprule
\textbf{Row} & \textbf{Column} & \textbf{Type} \\
\midrule
688 & 866 & 1 \\
507 & 369 & 2 \\
830 & 300 & 2 \\
923 & 101 & 2 \\
\bottomrule
\end{tabular}
\end{minipage}

\end{table}

We list in Table~\ref{tab:hotpixels} the hot pixels that remained bright at the same detector coordinates across multiple images. We attribute these pixels to intrinsic defects in the CMOS sensor; if uncorrected, they may produce false positives during noise filtering and stellar detection. These pixels should be masked or otherwise corrected to mitigate their impact on scientific measurements.

We did not identify any additional pixels showing persistent high-DN behavior within the analyzed dataset. This result suggests that widespread defective pixels are unlikely and that the small number of identified hot pixels should have little effect on observations of the asteroid surfaces.

\subsection{Bias frames}
\label{sec:bias}
Bias frames are used to characterize the detector offset and its temporal variation. In this section, we calibrate the bias level.
Since images with zero exposure time cannot be acquired with the present instrument, images taken with an exposure time of 0.224 ms were used as bias frames. Bias data were obtained at multiple epochs (October 2024, January 2025, and February 2025), acquiring a total of 200 bias frames.\\

The obtained data were analyzed in the following three steps. First, we removed bad pixels using a pre-established bad pixel map. Second, for each bias frame, the mean pixel value of the frame was subtracted in order to remove offsets arising from temporal variations in the bias level, which are likely associated with changes in the electronic state of the detector.\\

The median bias level of individual frames varies between 15 DN and 25 DN. Over the entire dataset, the overall median bias level is 17 DN, with a standard deviation of 1.3 DN.\\

Third, the 200 bias frames were combined using pixelwise median values to generate master bias frames for each acquisition period (October 2024, January 2025, and February 2025).\\

A comparison of the resulting master bias frames reveals no significant evolution of large scale structures, indicating that the spatial bias pattern remained stable over a timescale of approximately three months.

\begin{figure}[htbp]
    \centering
    \includegraphics[width=0.48\linewidth]{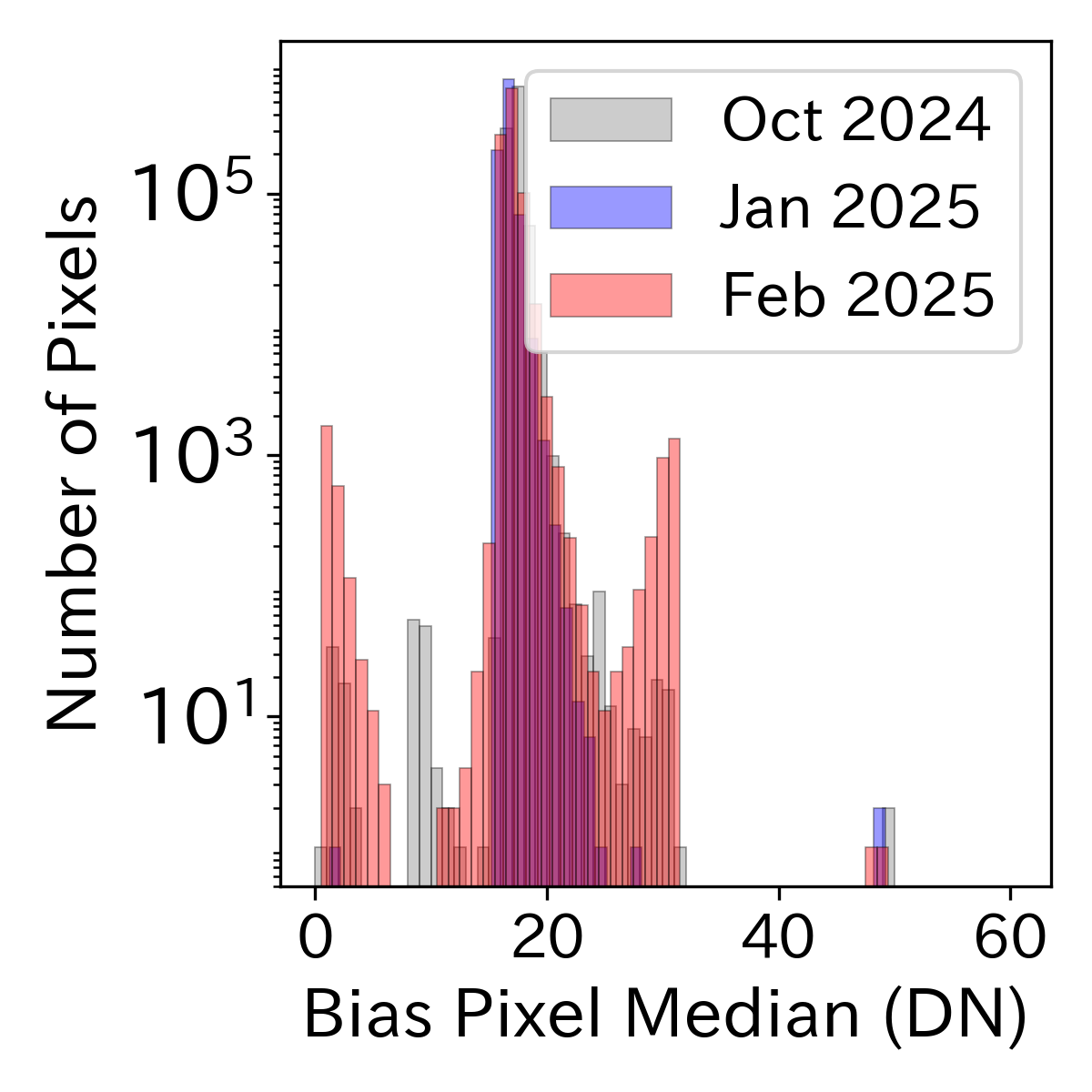}
    \hfill
    \includegraphics[width=0.48\linewidth]{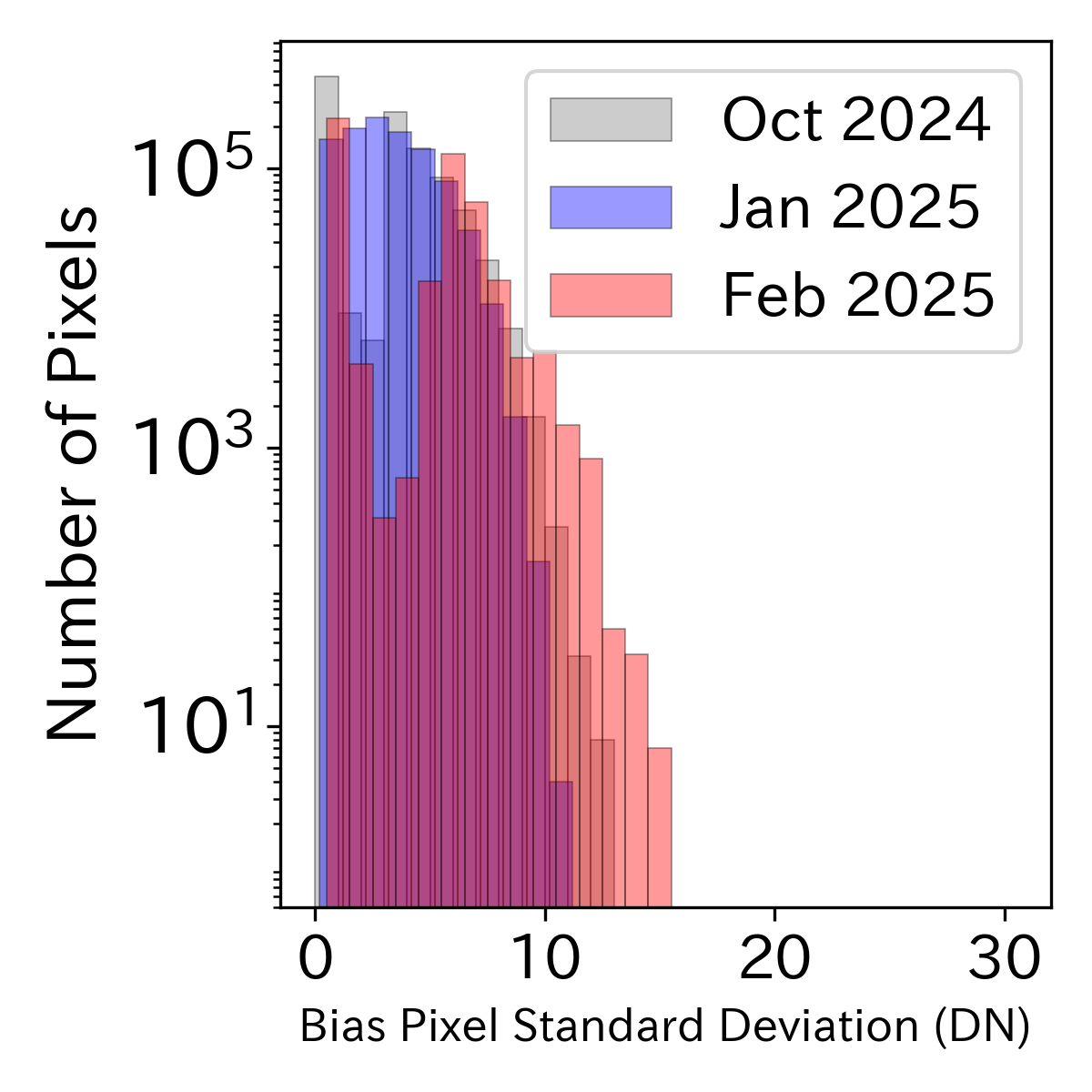}
    \caption{ (a) Distribution of the pixel-wise median bias levels derived from bias images acquired with an exposure time of 0.224 ms, used as a proxy for zero-exposure frames. (b) Histogram of pixel-wise standard deviation values  computed across the bias frames.}
    \label{fig:bias_AFC1_hist}
\end{figure}

We applied the same procedure to AFC2. For AFC2, bias frames acquired in February 2025 with 0.224 $m$s of exposure time  were used to generate a master bias image, and the median bias pixel value was calculated for each frame. \\

\begin{figure}[htbp]
    \centering

    \begin{subfigure}{0.33\linewidth}
        \centering
        \includegraphics[width=\linewidth]{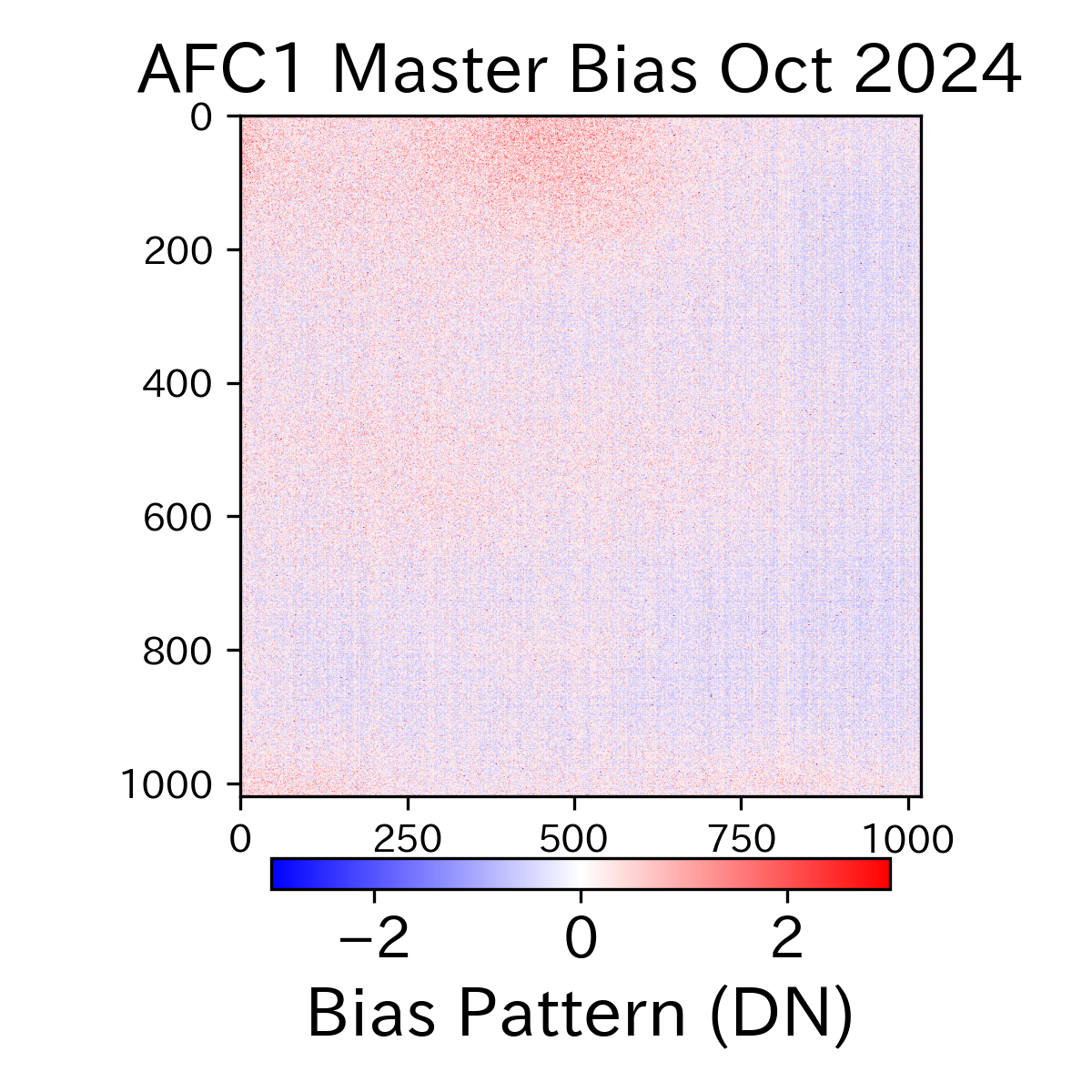}
        \caption{AFC1, October 2024}
        \label{fig:bias_afc1_oct}
    \end{subfigure}
    \hfill
    \begin{subfigure}{0.33\linewidth}
        \centering
        \includegraphics[width=\linewidth]{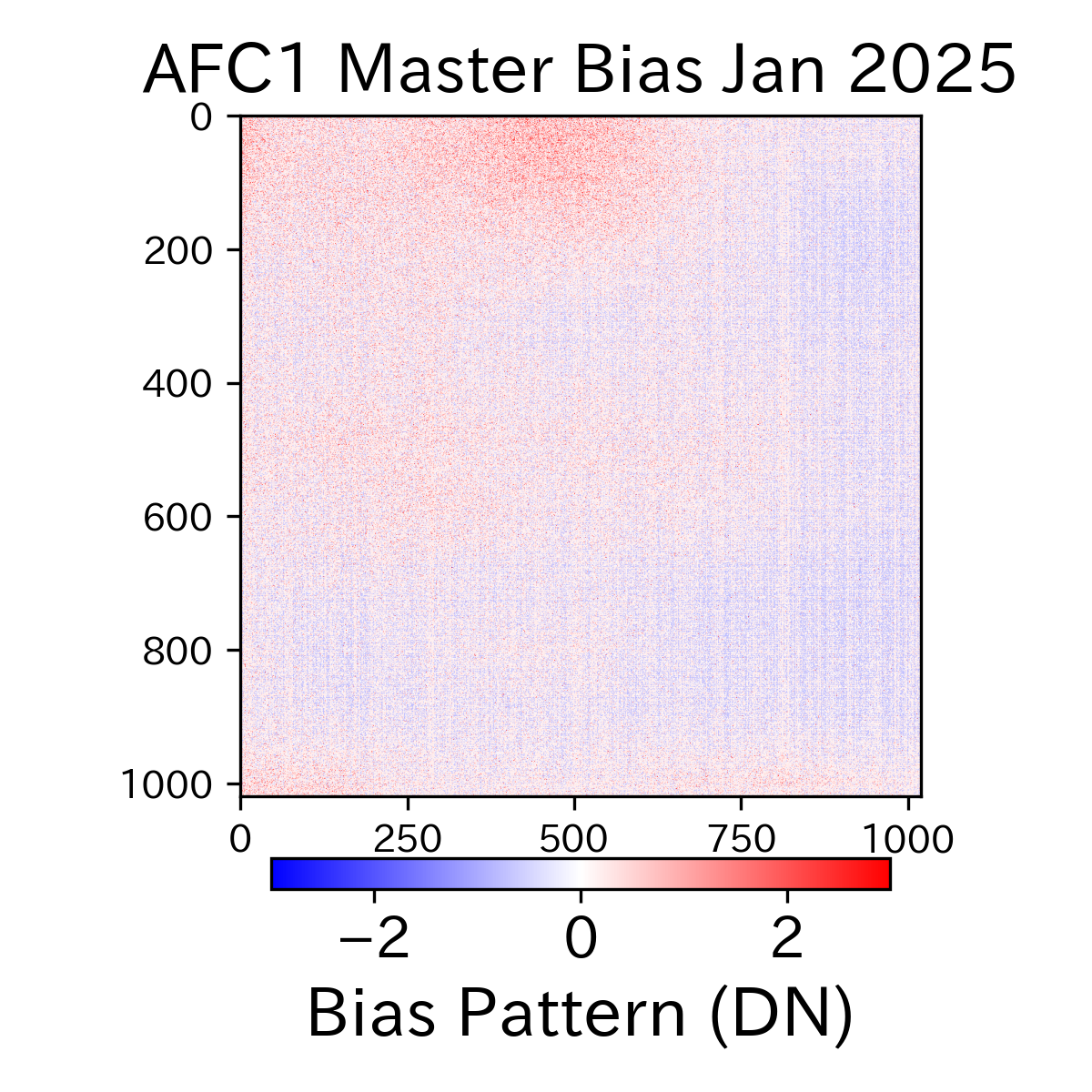}
        \caption{AFC1, January 2025}
        \label{fig:bias_afc1_jan}
    \end{subfigure}

    \vspace{0.005em}

    \begin{subfigure}{0.33\linewidth}
        \centering
        \includegraphics[width=\linewidth]{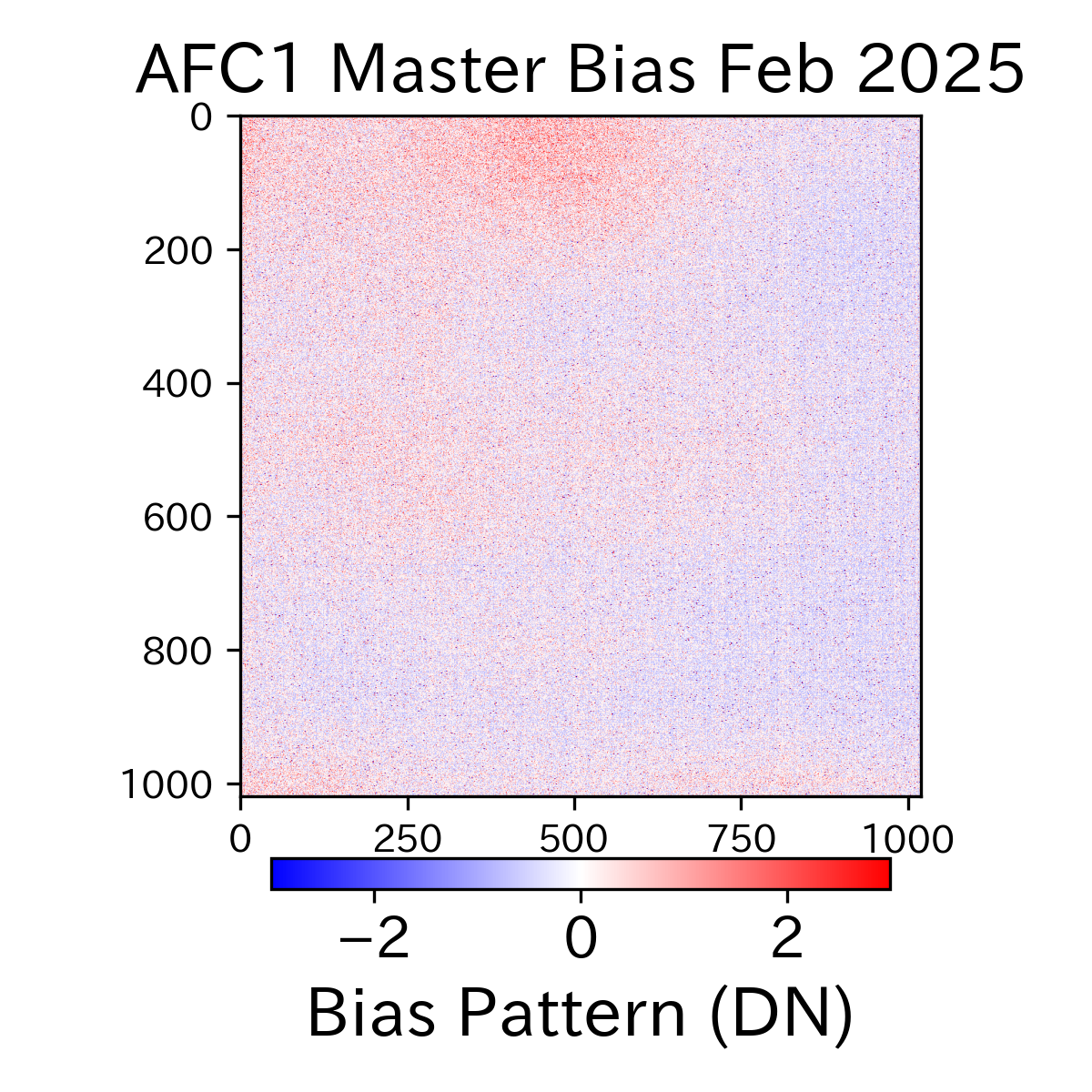}
        \caption{AFC1, February 2025}
        \label{fig:bias_afc1_feb}
    \end{subfigure}
    \hfill
    \begin{subfigure}{0.33\linewidth}
        \centering
        \includegraphics[width=\linewidth]{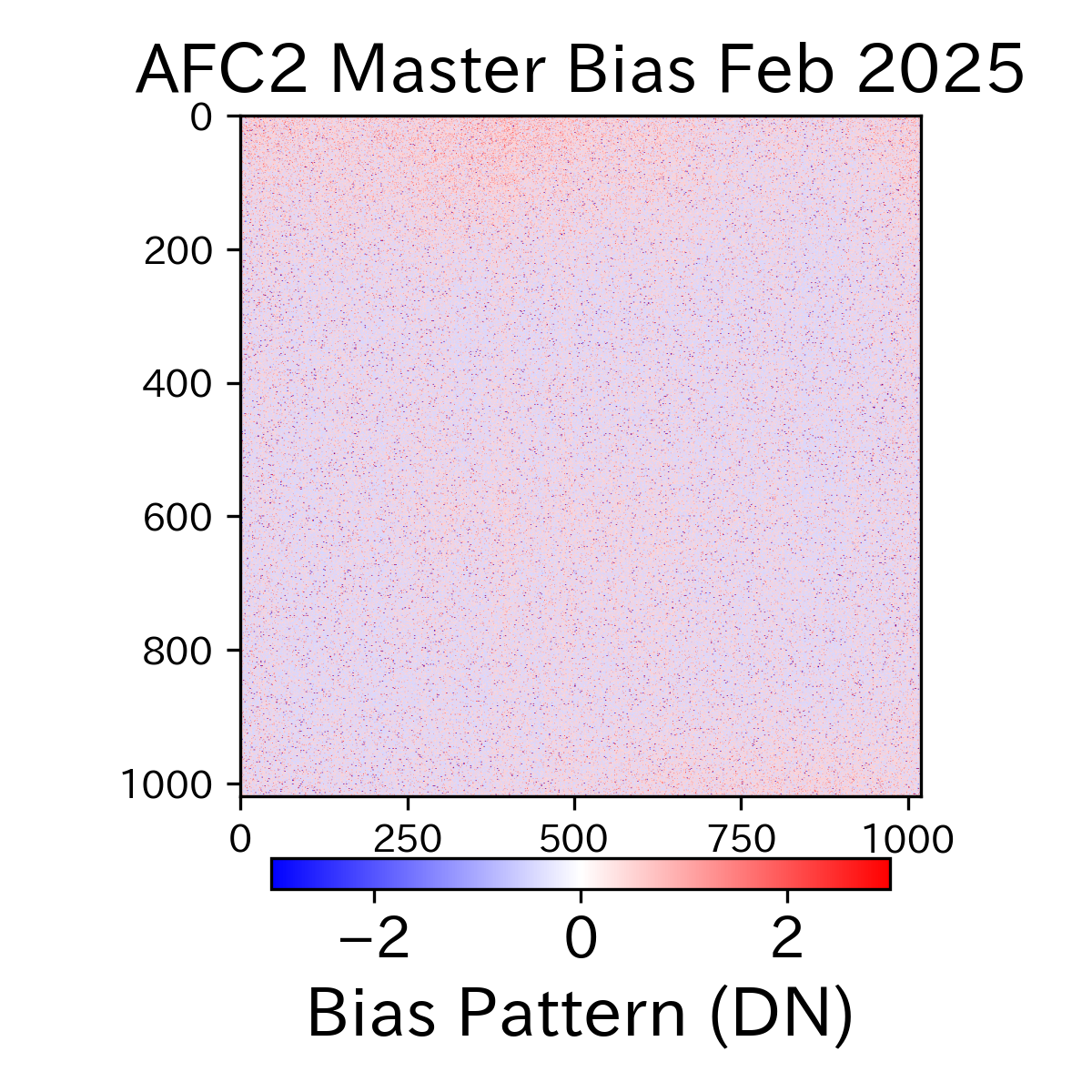}
        \caption{AFC2, February 2025}
        \label{fig:bias_afc2_feb}
    \end{subfigure}

    \caption{
    Comparison of the monthly bias patterns obtained at different epochs.
    Panels (a)--(c) show AFC1 in October 2024, January 2025, and February 2025, respectively, while panel (d) shows AFC2 in February 2025.
    Each master bias was median-combined from a stack of corrected bias images.
    }
    \label{fig:bias_patterns}
\end{figure}

\begin{figure}[htbp]
    \centering

    \begin{subfigure}{0.48\linewidth}
        \centering
        \includegraphics[width=\linewidth]{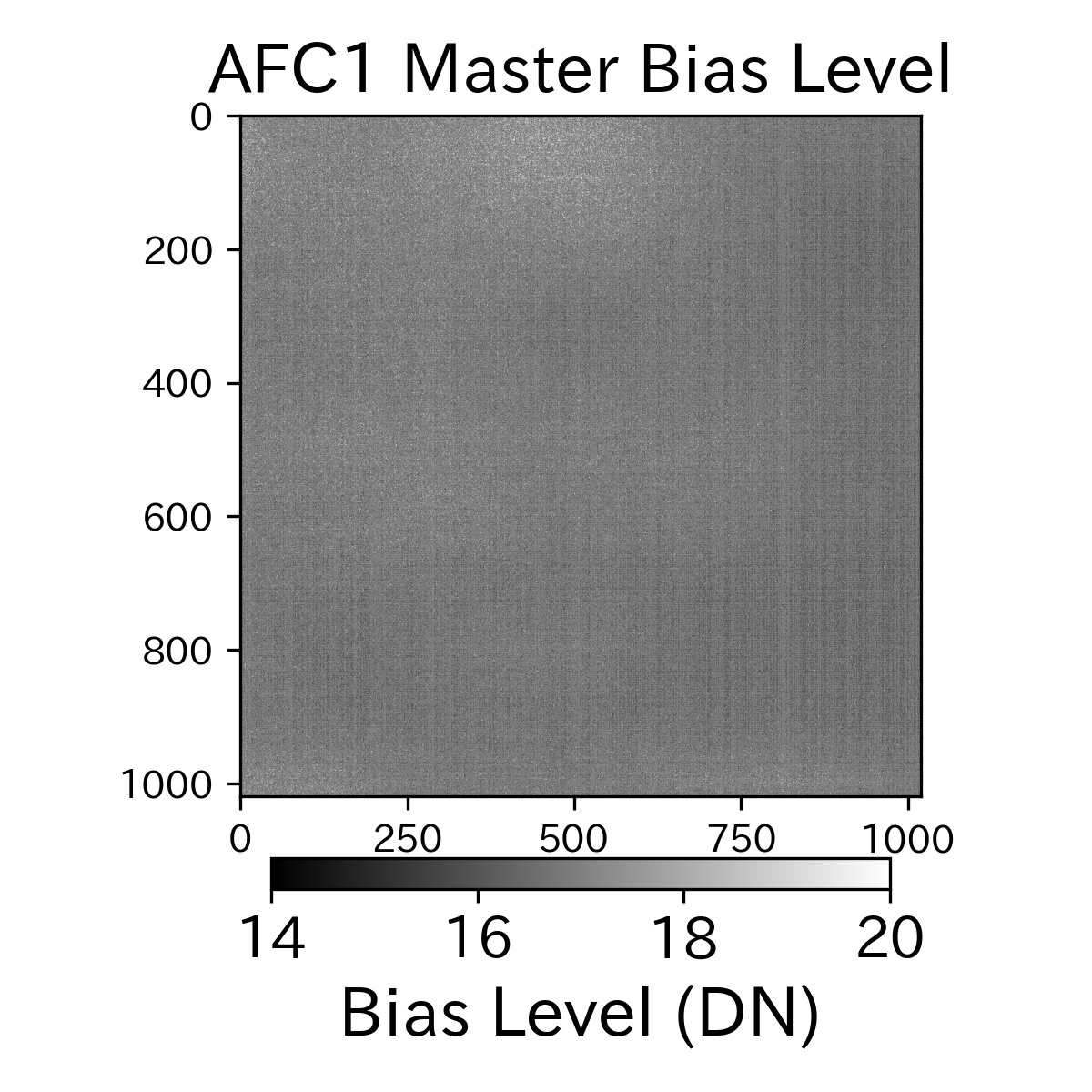}
        \caption{AFC1 bias level}
        \label{fig:bias_level_afc1}
    \end{subfigure}
    \hfill
    \begin{subfigure}{0.48\linewidth}
        \centering
        \includegraphics[width=\linewidth]{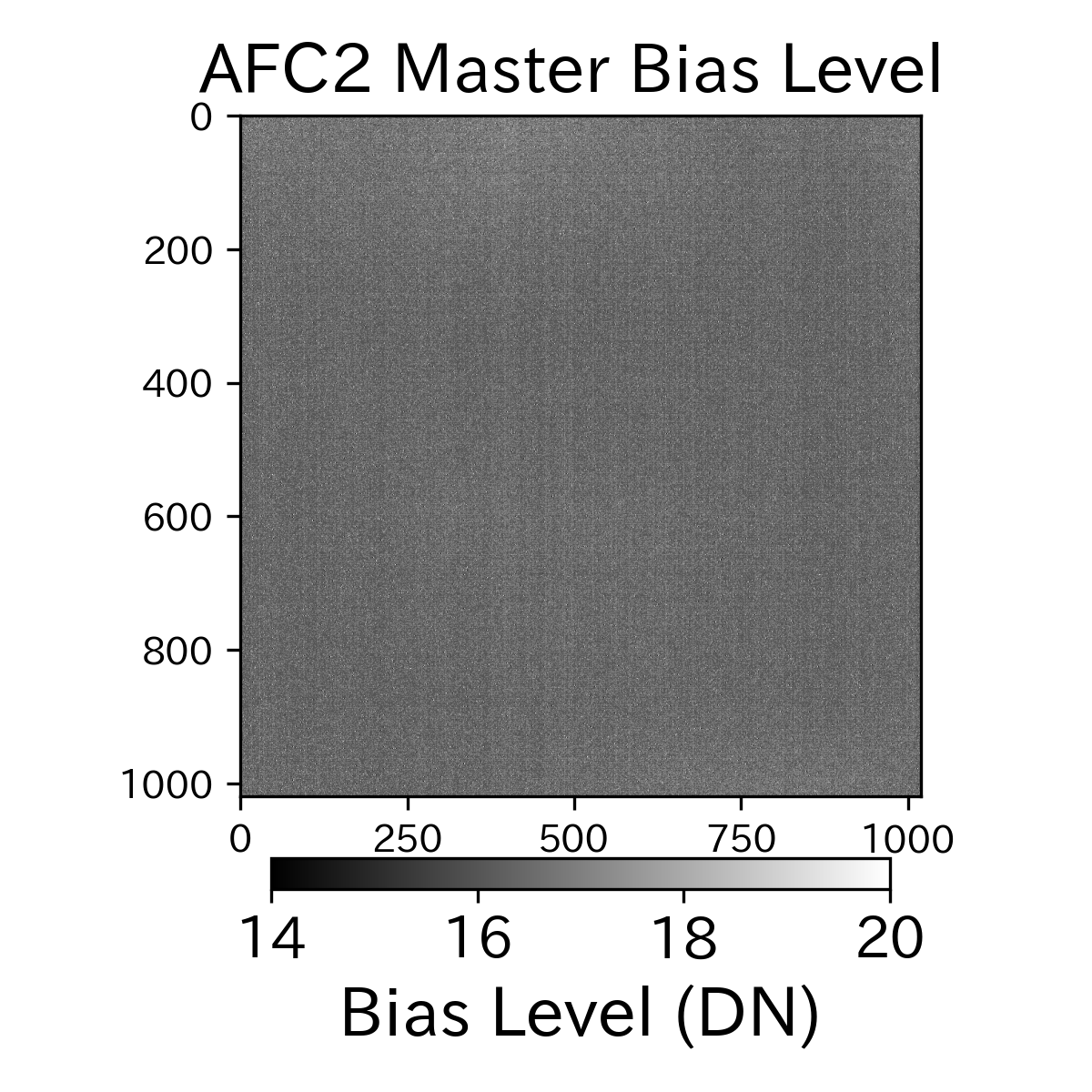}
        \caption{AFC2 bias level}
        \label{fig:bias_level_afc2}
    \end{subfigure}

    \caption{
    Master bias level maps derived from all available bias images for (a) AFC1 and (b) AFC2.
    The median bias levels are 17.0 DN and 16.5 DN, with standard deviations of 1.3 DN and 2.0 DN, respectively.
    }
    \label{fig:bias_level}
\end{figure}

The analysis revealed that the median bias level for AFC2 was 16.5 DN, with a standard deviation of 2 DN. Both the spatial structure of the master bias and the overall bias level show no significant differences when compared with those obtained for AFC1 (Figs. \ref{fig:bias_patterns} and \ref{fig:bias_level}). In particular, the median bias values and their dispersions fall within a similar range for the two detectors, indicating no substantial difference in their bias characteristics.\\

Furthermore, we found a strong peak around DN $\sim$30. This is likely attributable to a specific type of noise ``Up-Down pattern noise'' and will be discussed in more detail in Section~\ref{sec:updown_noise}.

\begin{figure}[htbp]
    \centering
    \includegraphics[width=0.48\linewidth]{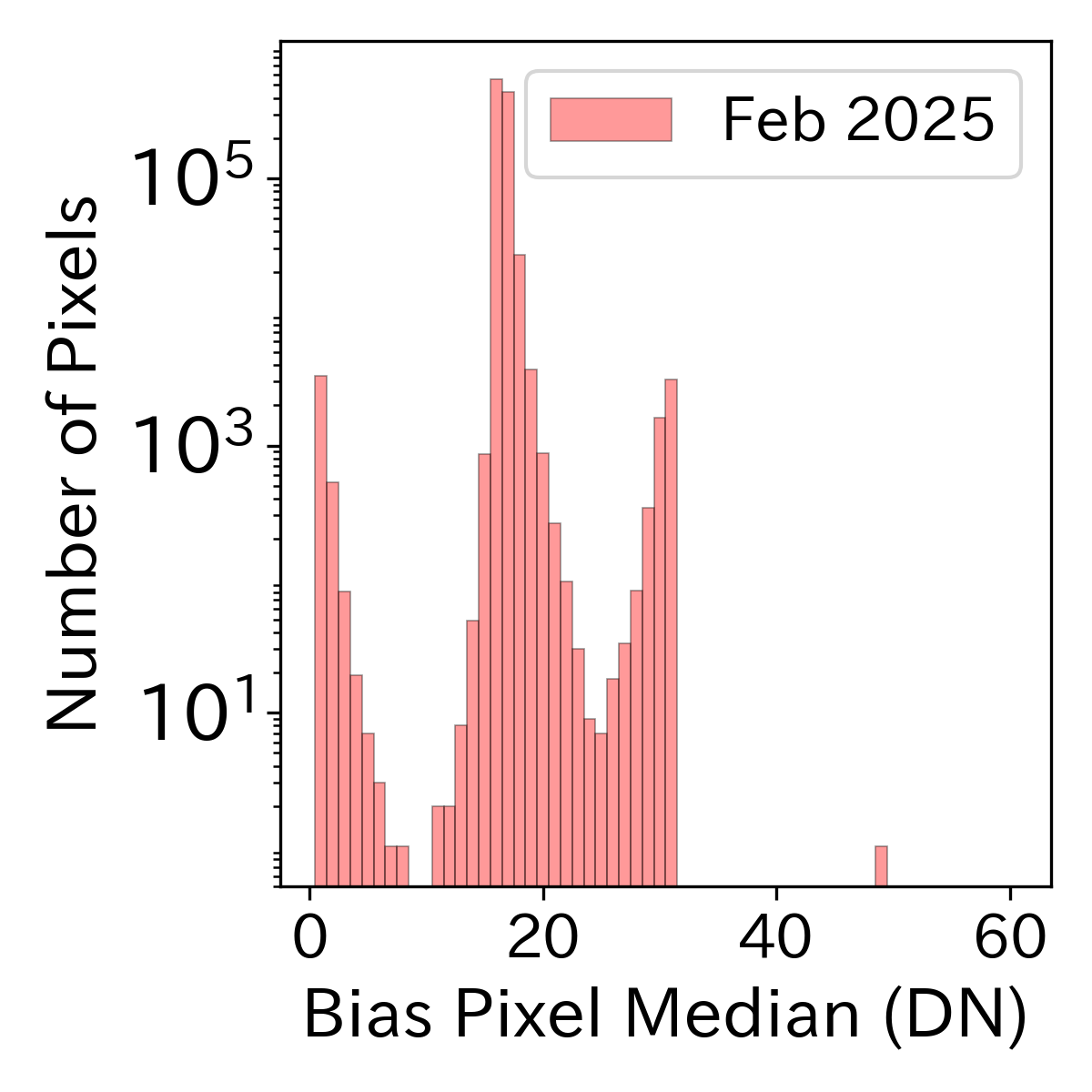}
    \hfill
    \includegraphics[width=0.48\linewidth]{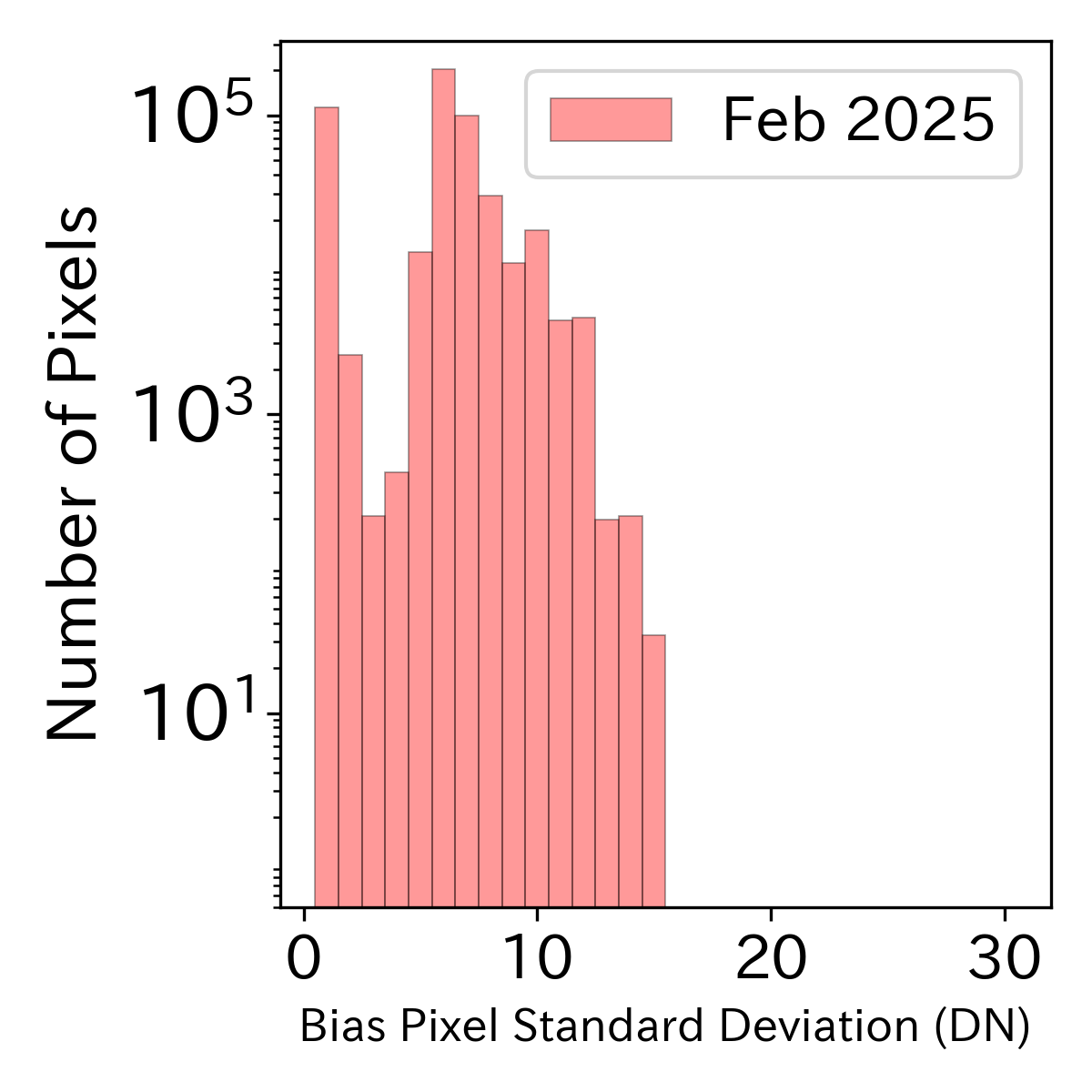}
    \caption{Pixel-wise bias characteristics of AFC2: (a) histogram of the pixel-wise median bias values, (b) histogram of the pixel-wise standard deviation of bias values.}
    \label{fig:bias_AFC2_hist}
\end{figure}

\FloatBarrier
\subsection{Dark current}
\label{sec:dark}
First, we investigated the behavior of dark frames acquired at short exposure times.
We used datasets acquired with 0.436 ms (123 frames), 1.285 ms (163 frames), 2.982 ms (102 frames), and 5.103 ms (95 frames) of exposure times. 
After subtracting the master bias map from each dark frame and excluding the identified bad pixels, we calculated the standard deviation of the bias subtracted DN value for each remaining pixel across the image frames to evaluate the detector readout noise. We then computed the median bias subtracted pixel value for each dark frame and calculated the mean and standard deviation of these median values within each dataset. \\

The median signal levels of the short exposure dark frames, including the bias offset, range from 15 to 25~DN. Table~\ref{tab:dark_stats} summarizes the statistics after bias subtraction. The measured DN levels are comparable to the median value determined from the bias frames, revealing that the contribution from dark current for these short exposure times ($\leq 5$~ms) is negligible in comparison to the bias variations and readout noise associated with the detector electronics. \\

In contrast, longer exposure dark frames showed a clear increase in both the median signal level and its frame to frame variation. The median value increased to 0.54 DN with a standard deviation of 0.83 DN at 999.93 ms, and further to 1.92 DN with a standard deviation of 1.54 DN at 3999.91 ms.\\

\begin{figure}[htbp]
    \centering

    \begin{subfigure}{0.48\linewidth}
        \centering
        \includegraphics[width=\linewidth]
        {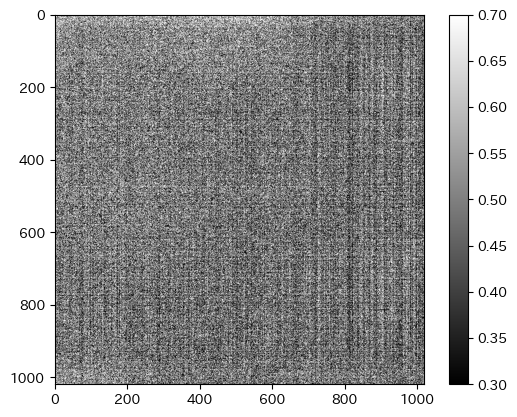}
        \caption{AFC1}
        \label{fig:master_dark_afc1}
    \end{subfigure}
    \hfill
    \begin{subfigure}{0.48\linewidth}
        \centering
        \includegraphics[width=\linewidth]
        {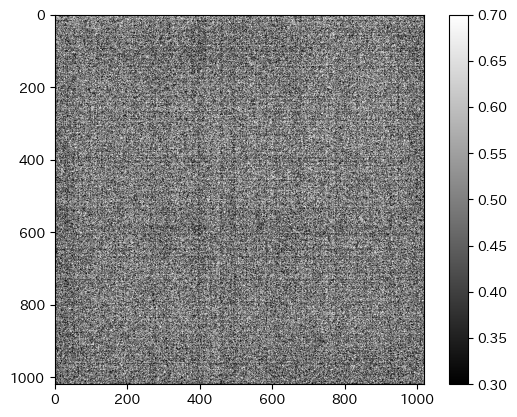}
        \caption{AFC2}
        \label{fig:master_dark_afc2}
    \end{subfigure}

    \caption{Master dark-current maps for (a) AFC1 and (b) AFC2.
        The bias level was subtracted from each dark frame, and the
        resulting signal was normalized by the corresponding exposure
        time. The maps are expressed in units of
        DN~s$^{-1}$~pixel$^{-1}$.
    }
    \label{fig:master_dark}
\end{figure}

The dark current signal increased with exposure time, becoming non-negligible ($\geq 0.1$~DN) for exposure times longer than approximately 0.2 s; dark current correction should therefore be applied to such observations. We constructed master dark current maps for AFC1 and AFC2, shown in Fig.~\ref{fig:master_dark}, by subtracting the corresponding master bias map from each dark frame, normalizing the residual signal by the exposure time, and calculating the median across multiple frames. These maps allow the dark current contribution to be estimated and removed from images acquired with different exposure times.

\begin{table}[htbp]
\centering
\caption{Statistics of dark frames at different exposure times.}
\label{tab:dark_stats}

\begin{tabular}{cccc}
\toprule
\textbf{Exposure time [ms]} &
\textbf{Frames} &
\textbf{Median [DN]} &
\textbf{Std [DN]} \\
\midrule
0.436    & 123 &  0.12 & 0.43 \\
1.285    & 163 & -0.06 & 0.37 \\
2.982    & 102 & -0.06 & 0.38 \\
5.103    & 95  & -0.01 & 0.39 \\
999.93   & 10  &  0.54 & 0.83 \\
3,999.91 & 10  &  1.92 & 1.54 \\
\bottomrule
\end{tabular}
\end{table}

\FloatBarrier
\subsection{Linearity}
\label{sec:linearity}
We evaluate the linearity of the AFC camera detector based on observations of the Earth–Moon system acquired on October 11, 2024. The detector response is expected to be linear with respect to the incident photon flux and exposure time. To verify this, we analyzed the relationship between exposure time and measured brightness using images obtained with exposure times of 0.436, 1.073, 1.921, and 5.103 ms.
A total of nine image sets for AFC1 and sixteen image sets for AFC2 were used in the analysis. Since the Earth signal saturates at exposure times of approximately 5 ms, and lunar observations are also partially affected by saturation, we restricted our analysis to non-saturated pixels. Specifically, pixels brighter than half of the saturation level at 5 ms were selected, excluding saturated pixels.\\

Because images within each set were acquired consecutively, this approach ensures that the analysis is performed on a consistent spatial region, minimizing uncertainties due to surface brightness variations. The brightness values were normalized relative to the measurements at 1.921 ms.\\

The obtained results are consistent with a linear relationship between exposure time and measured brightness for non-saturated pixels over the tested exposure-time range of 0.436–5.103 ms. However, at 5 ms, particularly for the Earth observations, saturation significantly reduces the number of usable pixels, restricting valid measurements to regions near the limb and the day–night boundary. This leads to increased uncertainty in the derived brightness values.
Overall, the results are consistent with a linear detector response over the tested exposure-time range of 0.436–5.103 ms for non-saturated pixels.\

The results obtained from the in-flight observations are consistent with the linear detector response characterized during ground calibration \citep{Vincent2026}. Although the in-flight observations alone provide limited constraints on the precise magnitude of any nonlinearity, these results support the continued applicability of the ground-based linearity characterization to in-flight data.

\begin{figure}[htbp]
    \centering
    \includegraphics[width=0.48\linewidth]{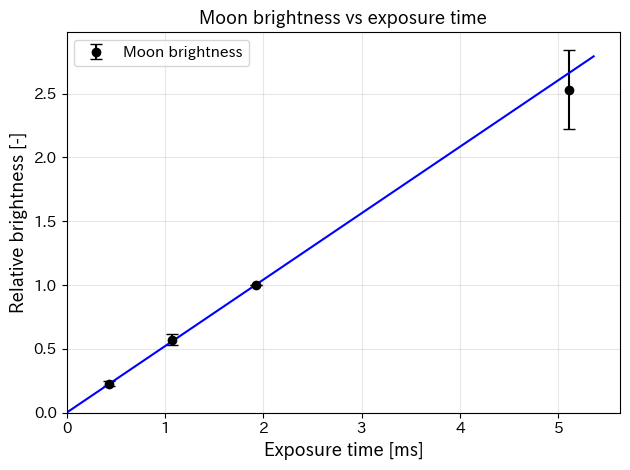}
    \hfill
    \includegraphics[width=0.48\linewidth]{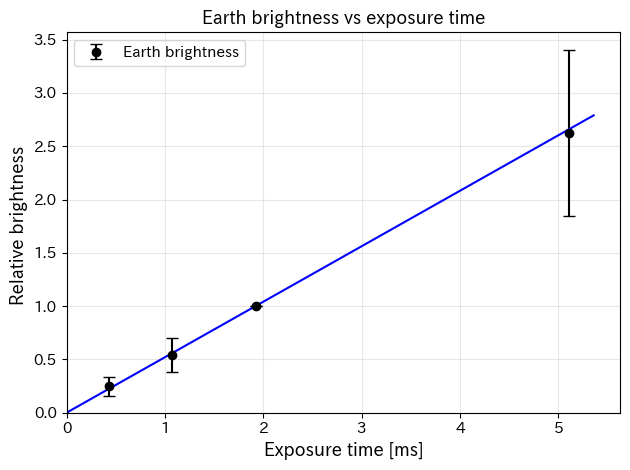}
    \caption{Linearity of the AFC detector response derived from observations of the Moon (a) and the Earth (b). 
Brightness values are normalized to those measured at an exposure time of 1.921 ms.}
    \label{fig:linearity}
\end{figure}

\FloatBarrier
\subsection{Point spread function}
\label{sec:psf}
We investigate the point spread function (PSF) of the AFC using Mars and the standard star Vega. Analysis of Mars images suggests the presence of an extended halo component that cannot be reproduced by a narrow PSF alone, motivating separate characterization of the narrow and broad PSF components. The broad component is particularly important when scattered light from a bright object extends over a large fraction of the field of view or across the entire image. We first characterize the narrow PSF using observations of Vega as a point source and then investigate the broad component using extended images of Mars.

\subsubsection{Narrow PSF}

We characterized the narrow PSF using 45 Vega images obtained with exposure times of 8.073, 12.103, 15.922, 19.952, and 23.983 ms. Vega is unresolved at the spatial resolution of the AFC and can therefore be treated as a point source. Its observed image is broadened over several pixels by the combined response of the optical system and detector.\\

\begin{figure}[htbp]
    \centering

    \begin{subfigure}{0.48\linewidth}
        \centering
        \includegraphics[width=\linewidth]
        {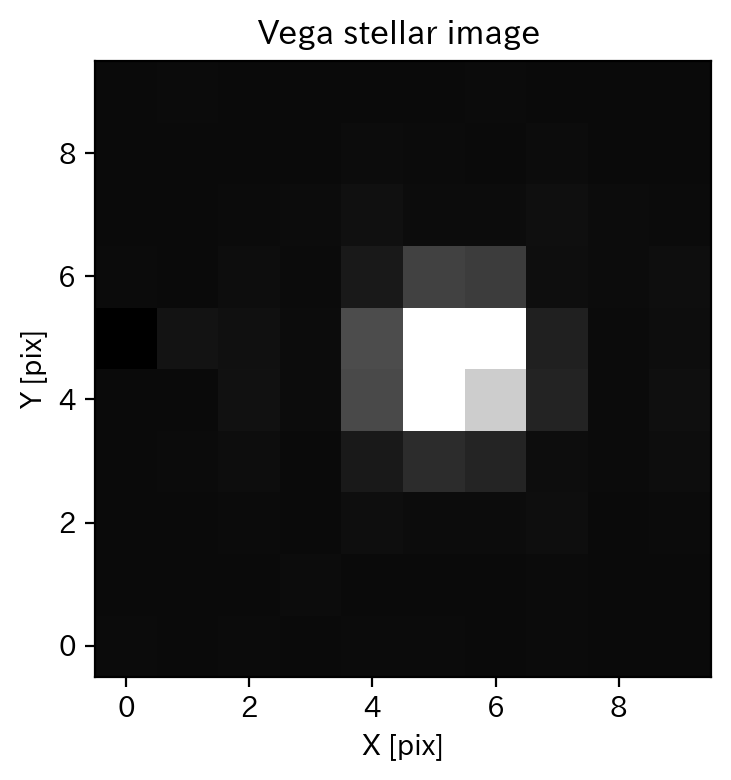}
        \caption{Typical stellar image used for two-dimensional
        Gaussian fitting.}
        \label{fig:vega_star_image}
    \end{subfigure}
    \hfill
    \begin{subfigure}{0.48\linewidth}
        \centering
        \includegraphics[width=\linewidth]
        {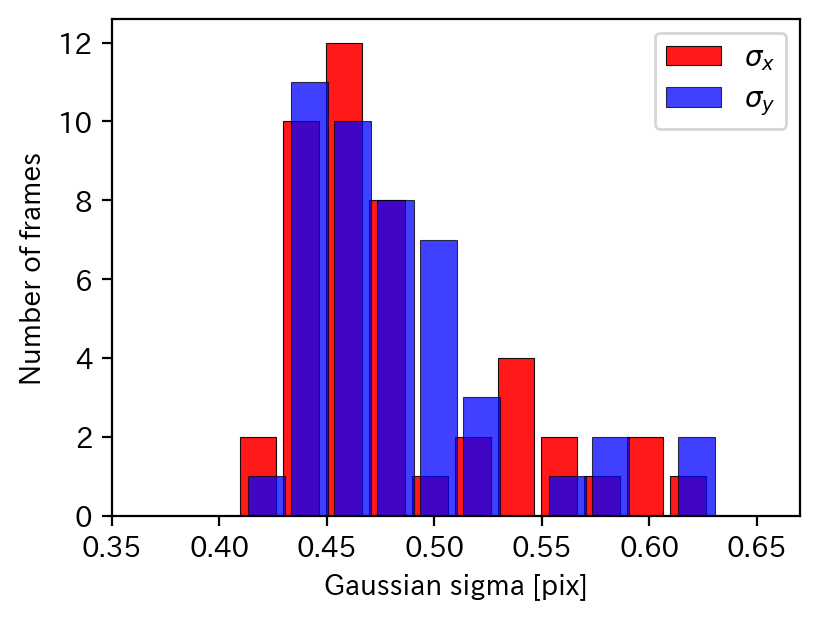}
        \caption{Distributions of the fitted Gaussian standard
        deviations, $\sigma_x$ and $\sigma_y$.}
        \label{fig:vega_sigma_distribution}
    \end{subfigure}

    \caption{
        PSF characterization using Vega observations.
        The fitted Gaussian widths are typically approximately
        0.4--0.6 pixels.
    }
    \label{fig:narrow_psf}
\end{figure}

For the analysis, we extracted a 20 $\times$ 20 pixel region centered on the pixel with the maximum intensity as shown in Fig. \ref{fig:vega_star_image}. The stellar image was modeled as a two-dimensional Gaussian distribution with independent standard deviations $\sigma_x$ and $\sigma_y$ in two directions. We estimated these parameters by applying an unweighted least-squares fit to the observed pixel values. \\

We fitted 45 Vega images, nine at each of the five exposure times, and obtained $\sigma_x$ and $\sigma_y$ values predominantly between 0.4 and 0.6 pixels (Fig. \ref{fig:vega_sigma_distribution}). The corresponding full widths at half maximum (FWHMs) are therefore

\begin{equation}
    \mathrm{FWHM}_{x,y}
    = 2\sqrt{2\ln 2}\,\sigma_{x,y}
    \approx 2.355\,\sigma_{x,y}
    \approx 0.94\text {--} 1.4\,\mathrm{pix}.
\end{equation}

The fitted PSF models indicate that approximately 36 -- 62\% of the total
stellar flux falls within the peak pixel, demonstrating that a substantial fraction of the flux from an unresolved source is concentrated in a single pixel.

\subsubsection{Broad PSF}
\label{sec:bpsf}
To characterize the broad component of the AFC point spread function (PSF), we analyzed images of Mars acquired during the flyby operation. In these images, Mars occupies a large fraction of the FoV, and scattered light associated with the broad PSF component cannot be neglected. In particular, the faint halo surrounding the Martian limb cannot be reproduced by the narrow PSF component alone, indicating the need for a model that includes more spatially extended components. \\

\begin{figure}[htbp]
    \centering
    \includegraphics[width=0.48\linewidth]{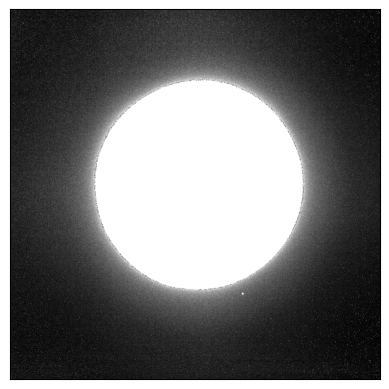}
    \hfill
    \includegraphics[width=0.48\linewidth]{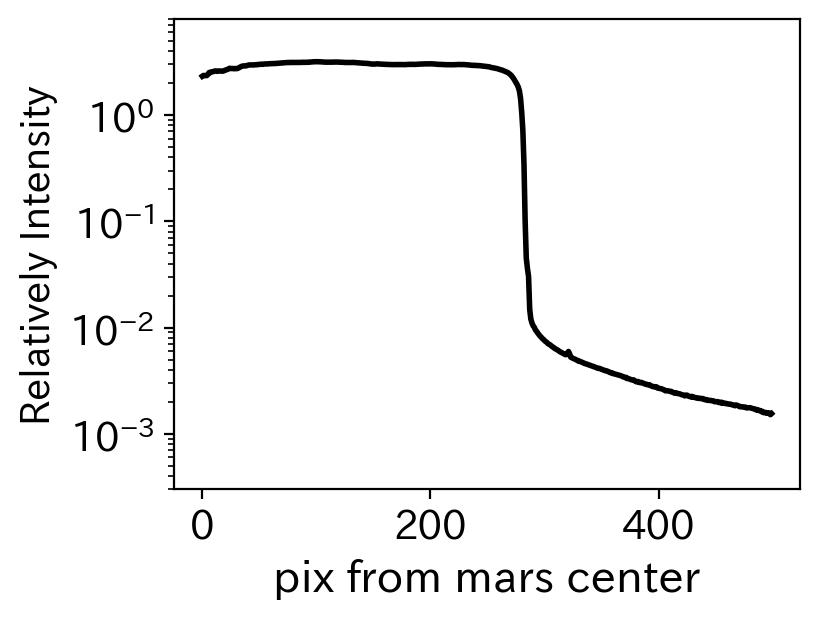}
    \caption{(a) Contrast-enhanced Mars image acquired by AFC, showing a faint halo   around the Martian disk. The bright point source in the lower-right corner is the satellite Phobos (AF1\_0CRG4N). (b) Radial brightness profile measured from the center of Mars. A long tail extending beyond the Martian limb is clearly visible, indicating the presence of a broad PSF–induced halo component.}
    \label{fig:broad_psf}
\end{figure}

We first derived an azimuthally averaged radial brightness profile from each original, unenhanced image, using the center of the Martian disk as the origin (Fig. \ref{fig:broad_psf}). The brightness at each radius was normalized by the brightness at the disk center and expressed as a relative intensity.\\

The resulting profiles show brightness smearing over several pixels near the Martian limb. They also reveal a low-intensity halo extending to approximately 100 pixels beyond the limb, with an intensity of approximately 0.3\% of the central brightness. The sharp intensity decrease near the limb is primarily associated with the narrow PSF component, whereas the slowly decaying outer profile indicates the presence of a broad PSF component (Fig. \ref{fig:broad_psf}).

In this study, we adopt a multi-component PSF model in which the point spread function is expressed as a linear combination of multiple Gaussian functions with different spatial extents, in addition to a narrow PSF component. This approach has been successfully applied to the analysis of small-body observations obtained by the Hayabusa and Hayabusa2 missions and has been demonstrated to be effective for quantitatively characterizing extended PSF components \citep{Ishiguro2014,Tatsumi2019}.
The PSF model used in this study is defined as follows:

\begin{equation}
\mathrm{PSF}(r)
=
A_0\,\mathrm{PSF}_{\mathrm{narrow}}(r)
+
\sum_{i=1}^{N} A_i G_i(r),
\label{eq:broad_psf}
\end{equation}
where
\begin{equation}
G_i(r)
=
\frac{\exp[-r^2/(2\sigma_i^2)]}
{\displaystyle\sum_{x,y}
\exp[-(x^2+y^2)/(2\sigma_i^2)]}.
\end{equation}
Here, $\mathrm{PSF}_{\mathrm{narrow}}(r)$ is the narrow PSF component determined from stellar observations independently of the Mars images. The extended (broad) PSF component is modeled as a linear combination of multiple two-dimensional Gaussian functions with standard deviations $\sigma_i$, where each coefficient $A_i$ represents the weight of the
corresponding Gaussian component. The values of $\sigma_i$ are chosen to sample the outer PSF structure over a wide range of spatial scales; specifically, we fixed the Gaussian widths at $\sigma_i = 10$, 20, 30, 50, 60, 80, 100, 120, 150, 180, and 240 pixels. These values were selected to cover the spatial extent of the observed halo, with finer sampling at small and intermediate scales, where the radial profile changes more rapidly, and wider spacing at larger scales, where the halo varies more gradually.\\

To reproduce the radial brightness profiles derived from the observed Mars images, a PSF model composed of these Gaussian components was constructed. Each Gaussian component was convolved with the Mars disk image, and the resulting model profile was compared with the observed profile. The coefficients $A_i$ were determined by a least squares fitting procedure, in which the root mean square (RMS) difference between the observed and model profiles was minimized. For physical consistency, the coefficients were constrained to be non-negative ($A_i\ge0$).\\

\begin{figure}[htbp]
    \centering
    \includegraphics[width=0.8\linewidth]{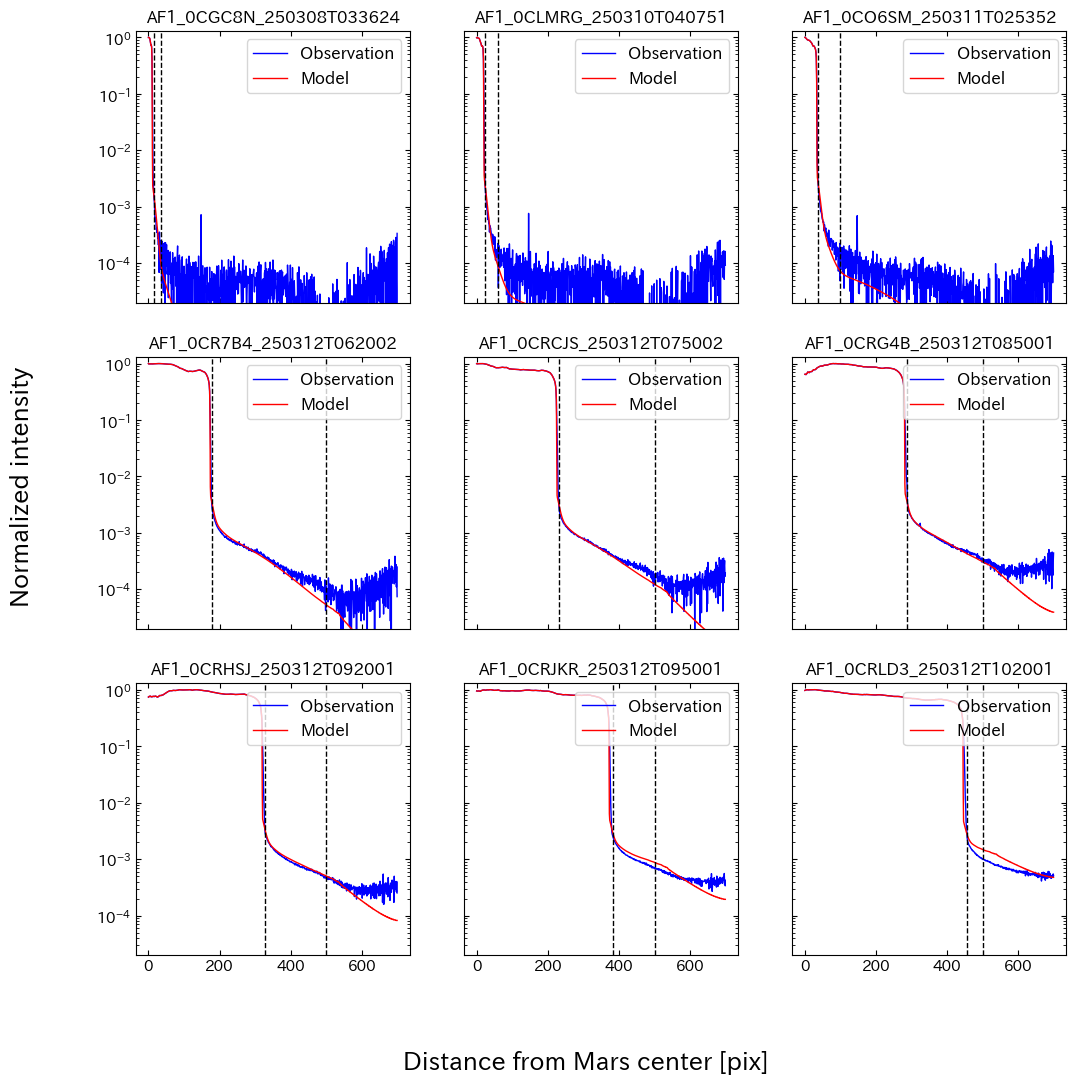}
    \caption{Comparison of the radial brightness profiles of nine observed Mars images (blue) with the corresponding profiles predicted using equation \ref{eq:broad_psf} and the common PSF parameters listed in Table \ref{tab:psf_gaussian} . Dashed lines indicate the boundaries of the fitted regions, where S/N $\geq 1$.}
    \label{fig:psf_profile}
\end{figure}

At large distances from the Martian limb, the signal becomes indistinguishable from the background noise. Therefore, the fitting was restricted to regions where the signal-to-noise ratio (S/N) exceeds unity, corresponding to radii inside the noise-dominated regime (indicated by the dashed lines in Fig. \ref{fig:psf_profile}). This restriction effectively suppresses the influence of background noise while allowing both the steep intensity drop near the limb and the subsequent gradual decay associated with the PSF-induced halo to be simultaneously reproduced.\\

We then modeled the faint halo observed around the Martian limb as light scattered by the PSF. We simultaneously fitted the model to nine unsaturated Mars images listed in Table~\ref{tab:mars_psf_data} ,all acquired with an exposure time of 0.436 ms and spanning apparent Martian radii from approximately 15 to 450 pixels, thereby obtaining a single common set of PSF parameters. We restricted the fit to regions with S/N $\geq 1$ and determined the coefficients $A_i$ by minimizing the least-squares differences between the observed and modeled radial profiles, subject to the physically motivated constraint $A_i \geq 0$. Of the 11 Gaussian components with fixed widths extending to $\sigma_i=240$ pixels, six were assigned zero amplitude by the optimization, indicating that the remaining five components were sufficient to represent the profiles within the adopted model. The resulting PSF model consistently reproduced both the steep intensity decrease near the limb and the extended scattered-light halo in all nine images. This agreement over a wide range of apparent Martian sizes demonstrates that the jointly optimized PSF model provides a robust representation of the observed brightness profiles.

\begin{table*}[htbp]
\centering
\caption{Mars observation data used for the PSF analysis.}
\label{tab:mars_psf_data}

\small
\begin{tabular}{lllll}
\toprule
\textbf{Data ID} &
\textbf{Exposure} &
\textbf{Observation time} &
\textbf{Distance to Mars} &
\textbf{Radius} \\
&
[ms] &
[UTC] &
[km] &
[pix] \\
\midrule

AF1\_0CGC8N & 0.436 & 2025-03-08 03:36:24 & $3.32 \times 10^{6}$ & 10.8 \\
AF1\_0CLMRG & 0.436 & 2025-03-10 04:07:51 & $1.79 \times 10^{6}$ & 20.1 \\
AF1\_0CO6SM & 0.436 & 2025-03-11 02:53:52 & $1.07 \times 10^{6}$ & 33.5 \\
AF1\_0CR7B4 & 0.436 & 2025-03-12 06:20:02 & $2.07 \times 10^{5}$ & 173.6 \\
AF1\_0CRCJS & 0.436 & 2025-03-12 07:50:02 & $1.60 \times 10^{5}$ & 225.1 \\
AF1\_0CRG4B & 0.436 & 2025-03-12 08:50:01 & $1.28 \times 10^{5}$ & 280.6 \\
AF1\_0CRHSJ & 0.436 & 2025-03-12 09:20:01 & $1.12 \times 10^{5}$ & 320.0 \\
AF1\_0CRJKR & 0.436 & 2025-03-12 09:50:01 & $9.66 \times 10^{4}$ & 372.3 \\
AF1\_0CRLD3 & 0.436 & 2025-03-12 10:20:01 & $8.08 \times 10^{4}$ & 445.0 \\

\bottomrule
\end{tabular}
\end{table*}

\begin{table}[htbp]
    \centering
    \caption{Gaussian widths, $\sigma_i$, and their optimized non-negative
    coefficients, $A_i$, for the broad PSF model. Only components with
    nonzero coefficients are listed.}
    \label{tab:psf_gaussian}

    \begin{tabular}{cc}
        \toprule
        $\boldsymbol{\sigma_i}$ [pix] &
        $\boldsymbol{A_i}$ \\
        \midrule
        10  & 0.00919104 \\
        30  & 0.00036500 \\
        50  & 0.00138108 \\
        180 & 0.00204384 \\
        240 & 0.00232992 \\
        \bottomrule
    \end{tabular}
\end{table}

\FloatBarrier
\subsection{Radiometric calibration}
\label{sec:radiometric}
\subsubsection{Stellar radiometric calibration}
\label{sec:radiometric_stellar}
The absolute radiometric response of the AFC was evaluated using observations of Vega ($\alpha$ Lyrae), whose spectral irradiance is accurately characterized by the CALSPEC standard star database. The reference spectrum (\texttt{alpha\_lyr\_stis\_012.fits}) was obtained from the HST/STIS CALSPEC archive. The expected detector count rate was calculated by convolving the Vega spectrum with the instrument spectral response:
\begin{equation}
    C_{\mathrm{model}}
    = \int F_{\lambda}(\lambda)\,R(\lambda)\,\mathrm{d}\lambda,
    \label{eq:vega_count_rate}
\end{equation}
where $F_{\lambda}(\lambda)$ is the Vega spectral irradiance and $R(\lambda)$ is the AFC spectral response. The response function accounts for the optical transmission, detector quantum efficiency, effective aperture area ($5.01 \times 10^{-4}\,\mathrm{m}^{2}$), and detector conversion gain  ($32\,\mathrm{e}^{-}/\mathrm{DN}$). The resulting predicted count rate was $2.53 \times 10^{5}\,\mathrm{DN}\,\mathrm{s}^{-1}$.\\

\begin{figure}[htbp]
    \centering
    \includegraphics[width=0.8\linewidth]{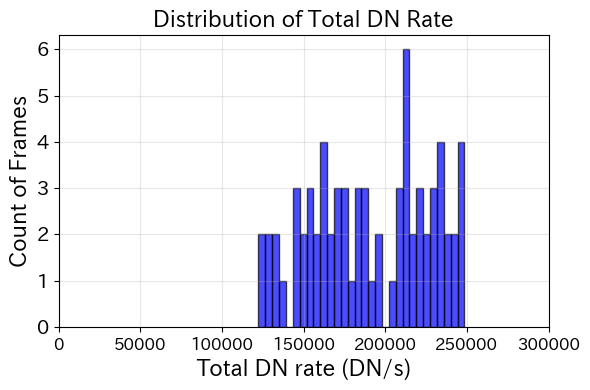}
    \caption{Distribution of the total Vega count rates measured by
    aperture photometry. The predicted count rate derived from the
    CALSPEC Vega spectrum and the AFC spectral response is
    $2.53 \times 10^{5}\,\mathrm{DN}\,\mathrm{s}^{-1}$,
    which is consistent with the upper end of the observed distribution.}
    \label{fig:vega_count_rates}
\end{figure}

The observed Vega count rates were obtained by aperture photometry for all available images after subtraction of the background level. Figure~\ref{fig:vega_count_rates} shows the distribution of the measured total count rates. The measured values range from approximately $1.2 \times 10^{5}$ to $2.5 \times 10^{5}\,\mathrm{DN}\,\mathrm{s}^{-1}$, with most measurements concentrated between $2.0 \times 10^{5}$ and $2.4 \times 10^{5}\,\mathrm{DN}\,\mathrm{s}^{-1}$. The highest measured count rates are consistent with the predicted value derived from the spectral convolution.\\

The upper envelope of the measured count-rate distribution agrees with the value predicted using the preflight radiometric response \citep{Vincent2026}. This agreement indicates that the maximum in-flight response of the detector remains consistent with its preflight characterization when the stellar PSF is centered on a region of high sensitivity of the CMOS pixels. The predicted count rate can therefore be regarded as an approximate upper bound for the Vega measurements.\\

The asymmetric distribution toward lower count rates may be explained by the non-unity fill factor and spatial variations in the intra-pixel response. Because the Vega PSF is undersampled and most of its flux is concentrated within only a few pixels, these variations are not spatially averaged as they would be for an extended or well sampled source. Small changes in the subpixel position of the stellar image can therefore alter the fraction of incident light recorded by the photosensitive regions, producing both the observed scatter between frames and a systematic reduction from the predicted count rate. Similar difficulties in stellar radiometry were reported for the
Dawn Framing Camera, whose front-illuminated CCD has a low fill
factor and a nonuniform intrapixel response \citep{Kovacs2024}.
By comparison, Rosetta/OSIRIS employed back-illuminated CCDs and
used stellar observations to determine its radiometric calibration
coefficients \citep{Tubiana2015}.\\

To assess whether the apparent brightness variation of Vega can be explained by the non-unity pixel fill factor, we performed an additional analysis using repeated images of Deimos. The fill factor itself is a fixed detector property; however, for an undersampled stellar image, changes in the sub-pixel position of the PSF alter the fraction of light falling on the photosensitive area. In contrast, the Deimos image extends over approximately five pixels, so the intra-pixel response is spatially averaged. We found no statistically significant variation in the brightness of the same region on Deimos among repeated observations. This result supports the interpretation that the variation in the apparent Vega brightness primarily reflects its sub-pixel position rather than a temporal change in detector sensitivity. \\

\begin{figure}[htbp]
    \centering
    \includegraphics[width=0.3\linewidth]{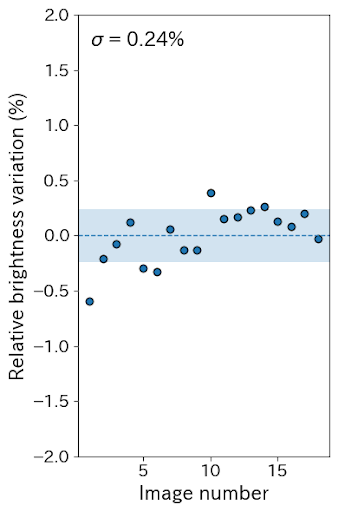}
    \caption{Relative brightness variations of the Deimos disk during flyby. The total brightnesses of the Deimos images were compared when its apparent image size was approximately 5 pixels. The relative brightness corrected for the distance between Hera and Deimos is shown. The standard deviation of the observed total brightness of Deimos 
    is $0.24\%$. The shaded area indicates the $\pm 1\sigma$ range.}
\label{fig:deimos_radiometric_stability}
\end{figure}

\FloatBarrier
\subsubsection{Lunar radiometric calibration}
\label{sec:radiometric_lunar}

In addition to the stellar calibration, we evaluated the radiometric calibration coefficients (RCCs) of the AFC cameras using the Moon as an extended reference source. Because lunar brightness depends on surface properties and illumination and viewing geometry, we compared the observed images with simulated lunar images generated for the corresponding observing conditions, following the method described by \citet{Yumoto2024}.\\

\begin{figure}[htbp]
    \centering
    \includegraphics[width=\linewidth]
    {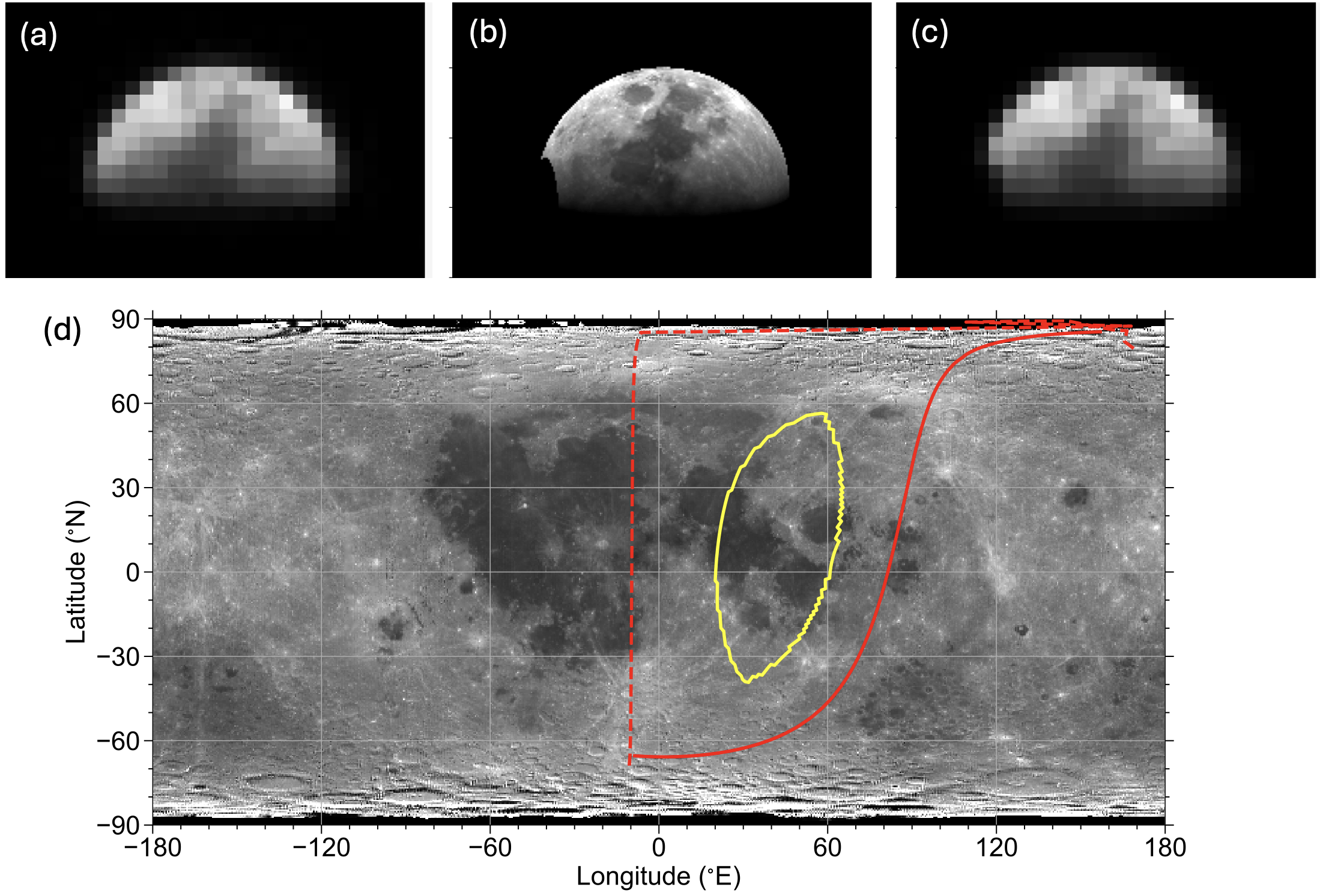}
    \caption{
    Observed and simulated lunar images. (a) Observed AFC lunar image. (b) Simulated lunar radiance image before rebinning and point-spread-function convolution; data are absent near the poles. (c) Simulated image after rebinning and convolution with the AFC point-spread function. (d) Observed region overlaid on a lunar map derived from Kaguya SP data. The solid and dashed red curves indicate the lunar limb and terminator, respectively, for the observation geometry. The yellow curve encloses the region where both incidence and emission angles are below $60^\circ$.}
    \label{fig:radiometric_moon_comparison}
\end{figure}

\begin{figure}[htbp]
    \centering
    \includegraphics[width=0.6\linewidth]
    {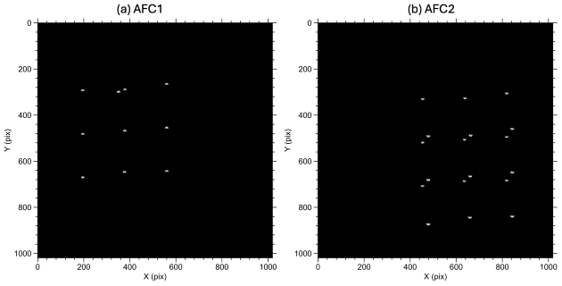}
    \caption{
    Positions of the lunar disk in all images used for the radiometric calibration, superimposed on the detector image planes of (a) AFC1 and (b) AFC2. The observations were acquired at different spacecraft attitudes, providing lunar measurements at different positions across the fields of view.}
    \label{fig:radiometric_moon_positions}
\end{figure}

We analyzed 24 AFC1 images and 36 AFC2 images acquired in 16-bit mode on 10--12 October 2024, a few days after launch, with exposure times shorter than 1.5~ms. During these observations, the spacecraft--Moon distance ranged from $2.02\times10^{6}$ to $2.54\times10^{6}$~km, corresponding to a lunar disk diameter of approximately 15--18 pixels in the AFC images. The phase angles ranged from $77^\circ$ to $79^\circ$, and the observed hemisphere was approximately centered on Mare Tranquillitatis (Fig.~\ref{fig:radiometric_moon_comparison}). No pixels on the lunar disk were saturated in the selected images. The observations were made at different spacecraft attitudes, placing the lunar disk at various positions spanning approximately 400 pixels within each camera's field of view (Fig.~\ref{fig:radiometric_moon_positions}).\\

We simulated each lunar observation using the method described by \citet{Yumoto2024}. The simulated lunar radiance, $I_{\mathrm{sim}}$, was calculated on a grid sampled at one-eighth of an AFC pixel:
\begin{equation}
    I_{\mathrm{sim}}
    =
    \frac{
        \int r(\lambda)J(\lambda)\Phi(\lambda)\,
        \mathrm{d}\lambda
    }{
        \int \Phi(\lambda)\,\mathrm{d}\lambda
    }
    \frac{1}{\pi D^{2}},
    \label{eq:lunar_simulated_radiance}
\end{equation}
where $\lambda$ is wavelength; $r(\lambda)$ is the lunar I/F spectrum at the observed location and viewing geometry; $J(\lambda)$ is the solar spectral irradiance at 1~AU; $\Phi(\lambda)$ is the AFC spectral response, including optical transmission and detector quantum efficiency; and $D$ is the Sun--Moon distance in astronomical units at the time of observation.\\

We obtained $r(\lambda)$ by correcting the lunar I/F spectrum at the standard geometry, $r_{\mathrm{std}}(\lambda)$, to the observation geometry:
\begin{equation}
    r(\lambda)
    =
    r_{\mathrm{std}}(\lambda)
    \frac{
        f(i_{\mathrm{obs}},e_{\mathrm{obs}},
        \alpha_{\mathrm{obs}})
    }{
        f(i_{\mathrm{std}},e_{\mathrm{std}},
        \alpha_{\mathrm{std}})
    },
    \label{eq:lunar_geometry_correction}
\end{equation}
where $i_{\mathrm{std}}$, $e_{\mathrm{std}}$, and $\alpha_{\mathrm{std}}$ are the standard incidence, emission, and phase angles at which $r_{\mathrm{std}}$ is defined, and $i_{\mathrm{obs}}$, $e_{\mathrm{obs}}$, and $\alpha_{\mathrm{obs}}$ are the corresponding angles of the AFC observation. The function $f$ describes the lunar photometric function.\\

To cover the AFC spectral bandpass, we used $r_{\mathrm{std}}$ and $f$ derived from the Lunar Reconnaissance Orbiter Wide-Angle Camera (WAC; \citealt{Sato2014}) over 360--600~nm and the Kaguya Spectral Profiler (SP; \citealt{Yokota2011}; \citealt{Kouyama2016}) over 600--1200~nm. We scaled the SP-derived $r(\lambda)$ spectrum to match the spectrum derived from WAC data at 600~nm, then linearly interpolated the combined spectrum onto a uniform wavelength grid with 10~nm spacing.\\

Figure~\ref{fig:radiometric_moon_comparison} compares an observed lunar image with the simulated images before and after accounting for the AFC spatial resolution. We rebinned the simulated radiance image in $8\times8$ subpixel blocks and convolved it with a two-dimensional Gaussian point spread function with a standard deviation of 0.45 AFC pixels to simulate the sampling of AFC. The lunar map in Fig.~\ref{fig:radiometric_moon_comparison} also indicates the lunar limb, terminator, and the region selected for radiometric calibration.\\

After correcting the observed images for bias and dark current, we divided the image signals by the exposure time to obtain the observed count rate, $S_{\mathrm{obs}}$, in $\mathrm{DN\,s^{-1}}$. We calculated the RCC for each image as the mean pixelwise ratio of $S_{\mathrm{obs}}$ to $I_{\mathrm{sim}}$, with the latter expressed in $\mathrm{W\,m^{-2}\,nm^{-1}\,sr^{-1}}$. We included only pixels with both incidence and emission angles below $60^\circ$, as illustrated in Fig.~\ref{fig:radiometric_moon_comparison}.\\

\begin{figure}[htbp]
    \centering
    \includegraphics[width=0.7\linewidth]
    {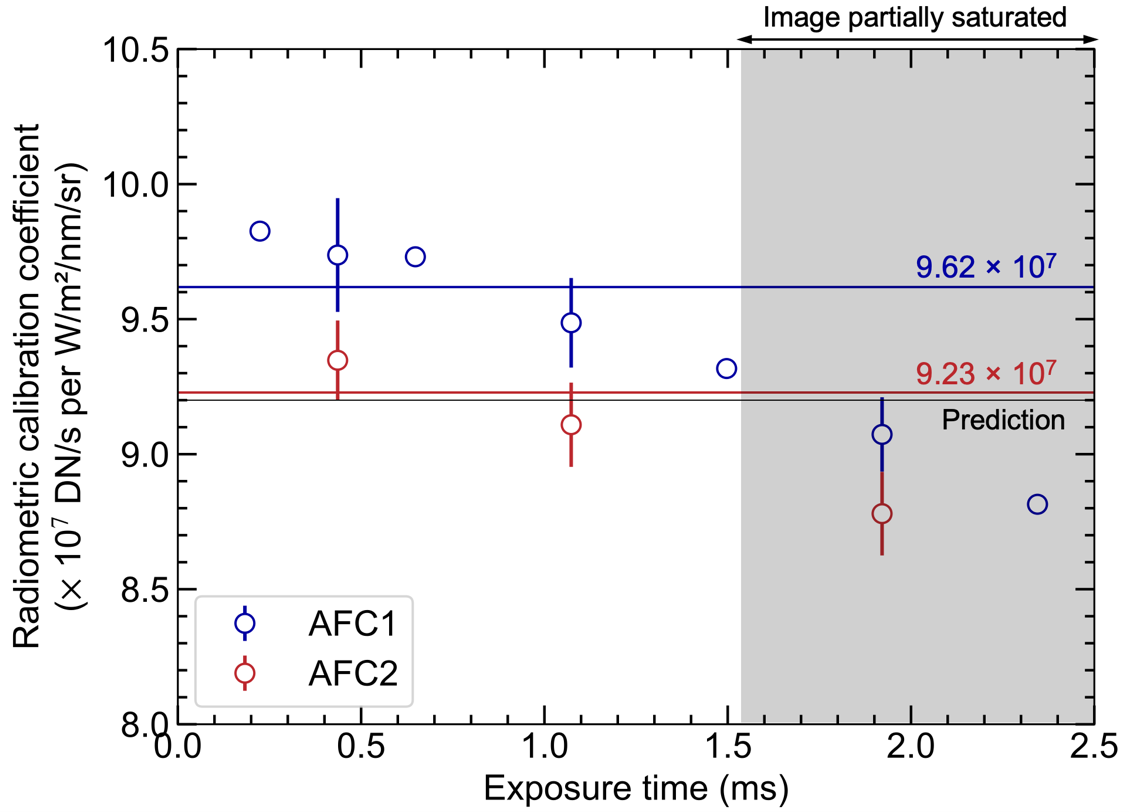}
    \caption{
    Radiometric calibration coefficients (RCCs) for AFC1 (blue) and AFC2 (red) derived from lunar observations as a function of exposure time. Error bars indicate the standard deviation among images acquired at the same exposure time; points without error bars represent single images. The shaded region indicates partial saturation; these observations were excluded when deriving the mean RCCs. Blue and red horizontal lines indicate the adopted mean coefficients for AFC1 and AFC2, respectively, and the black horizontal line shows the ground-calibration prediction \citep{Vincent2026}.}
    \label{fig:radiometric_moon_coefficients}
\end{figure}

Figure~\ref{fig:radiometric_moon_coefficients} shows the RCCs as a function of exposure time. The coefficients derived from individual lunar images decreased systematically with increasing exposure time, by approximately 5\% between 0.2 and 1.5~ms, although no lunar pixels were saturated over this range. A decrease in sensitivity with increasing exposure time was also observed during ground-based integrating-sphere measurements, with an approximately 20\% decrease between 0.2 and 1.5~ms \citep{Vincent2026}. The origin of the exposure-time dependence observed in the lunar calibration remains unclear. The linearity analysis in Section~3.5 provides limited constraints on small departures from linearity and therefore does not establish whether this trend reflects an intrinsic detector response or other systematic effects.\\

We adopted the mean RCCs over exposure times of 0.2--1.5~ms as representative values:
\begin{equation}
    \begin{aligned}
        \mathrm{RCC}_{\mathrm{AFC1}}
        &= (9.62 \pm 0.72)\times10^{7},\\
        \mathrm{RCC}_{\mathrm{AFC2}}
        &= (9.23 \pm 0.69)\times10^{7},
    \end{aligned}
    \qquad
    \left[
        \frac{\mathrm{DN\,s^{-1}}}
        {\mathrm{W\,m^{-2}\,nm^{-1}\,sr^{-1}}}
    \right].
    \label{eq:lunar_adopted_rcc}
\end{equation}
The quoted uncertainties of $\pm7.5\%$ were calculated by adding the $\pm2.5\%$ uncertainty associated with the observed exposure-time dependence and the $\pm5\%$ uncertainty in the simulated lunar radiance \citep{Yumoto2024}. Both coefficients agree with the ground-calibration prediction within these uncertainties \citep{Vincent2026}. These results characterize the AFC response to spatially extended targets and complement the stellar calibration.\\

\FloatBarrier
\subsection{Ghost and noise pattern}
\label{sec:noise_ghost}
\subsubsection{Up-Down pattern noise}
\label{sec:updown_noise}
We observed distinctive noise patterns in the AFC images. Although their DN amplitude was relatively small compared with the signal from bright objects, such as Mars or Deimos, it was significant relative to the background level in dark regions. This noise appears as pairs of horizontally adjacent pixels with markedly different DNs. Since it can affect the detection limit of stars and dust, as well as the morphology of faint objects, careful treatment is required, particularly in low-signal regions. We refer to this pattern as “Up–Down noise”, and in this section we describe its characteristics and possible mitigation methods.\\

\begin{figure}[htbp]
    \centering
    \includegraphics[width=0.48\linewidth]{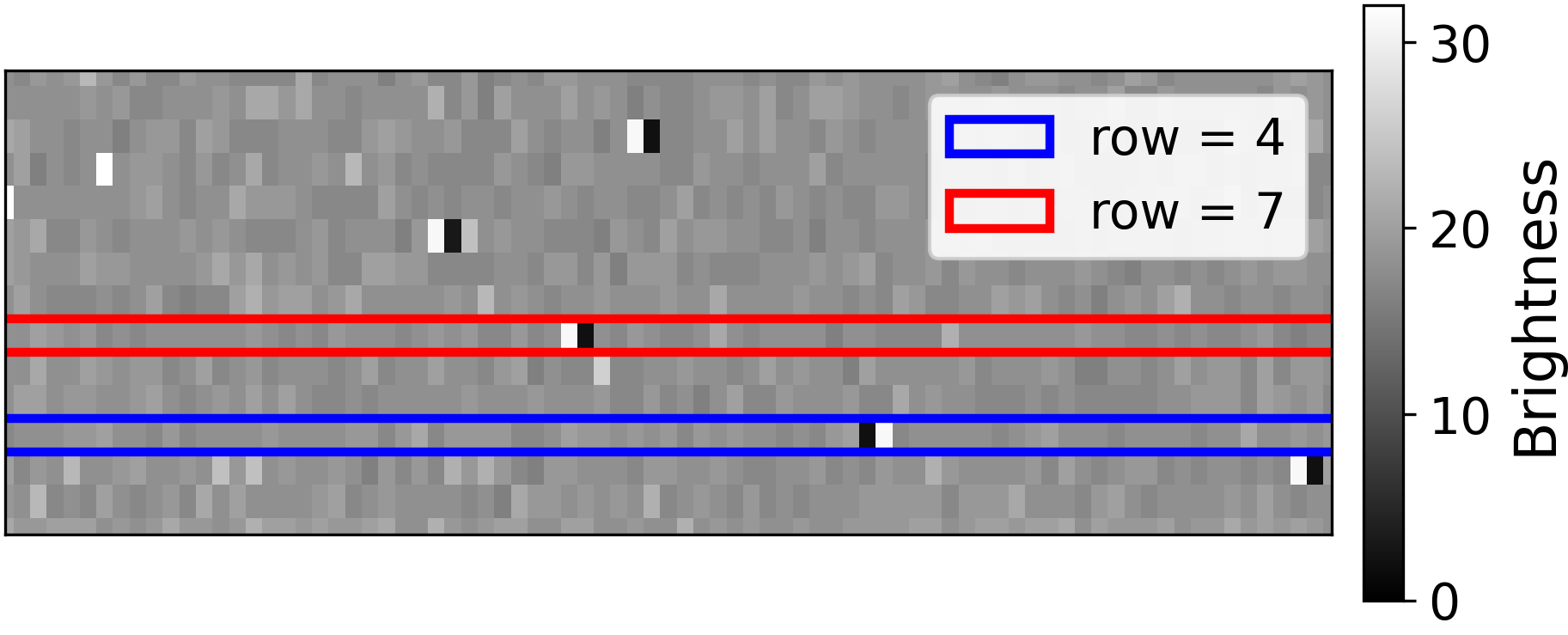}
    \hfill
    \includegraphics[width=0.48\linewidth]{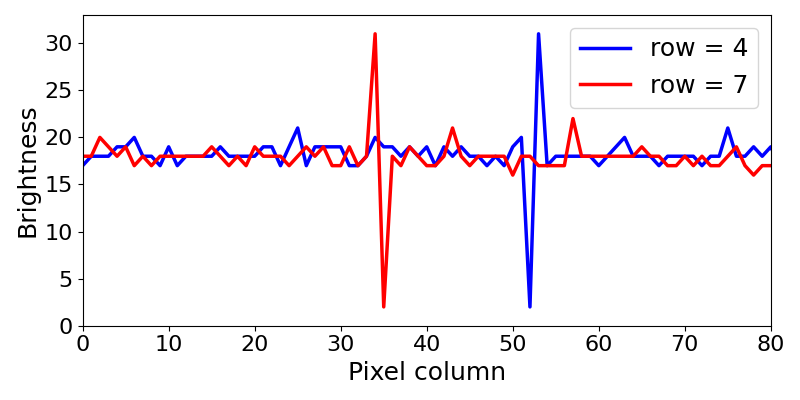}
    \caption{(a) Example of Up–Down noise in AFC1\_01CGLU\_241024T042121\_1A and (b) its brightness profile. The Up–Down pair exhibits significantly higher or lower DN values compared to the surrounding pixels (16–21 DN).}
    \label{fig:updown}
\end{figure}

A typical example of the Up–Down noise is shown in Fig. \ref{fig:updown}. The “Up” pixel exhibits a count value approximately 30 DN higher than the corresponding “Down” pixel. The Down pixels tend to take values close to multiples of 16 (e.g., 0, 16, and 32), or those values plus 1–2 DN. In contrast, the Up pixels are typically near higher multiples of 16 (e.g., 32 or 48), or slightly below these values by 1–2 DN.\\

This noise is predominantly observed in dark regions of the image. Although its presence in bright regions cannot be ruled out, it is difficult to identify due to the larger intrinsic signal variation. Because the noise introduces a characteristic DN difference between adjacent pixels, its relative impact is greater in low-signal regions.\\

The Up–Down noise is observed in cruise-phase data as well as in images containing optical ghost features caused by Mars during the flyby. In particular, it appears at high density near the edges of Mars and Deimos, as well as around optical ghost features. On the other hand, no such noise was detected in images where the DN offset was effectively zero during the same period.

To detect Up–Down noise, we identify pixel pairs consisting of a positive peak exceeding $+2.5\sigma$ relative to the local background and an adjacent negative dip below $-2.5\sigma$. This criterion effectively identifies candidate Up-Down pairs in dark images. For example, approximately 8,300 Up–Down noise pairs were identified in the image AFC1\_01CGLU\_241024T042121, corresponding to about 1.7$\%$ of all pixels.\\

Applying this detection method to AFC1 images acquired between 24 October and 10 November 2024, we found that the occurrence frequency of Up–Down noise  depends strongly on exposure time, reaching up to 6$\%$ of pixels in some cases. However, near object boundaries where intrinsic signal gradients are large, distinguishing noise from real signal becomes difficult, and both false detections and missed detections may occur.
\begin{figure}[htbp]
    \centering
    \includegraphics[width=0.48\linewidth]{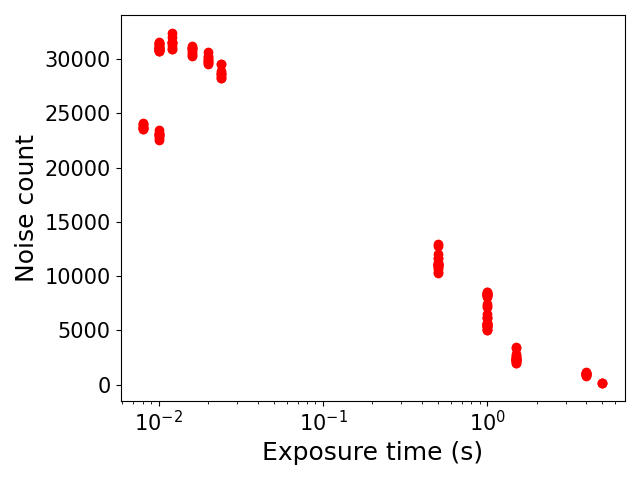}
    \hfill
    \includegraphics[width=0.48\linewidth]{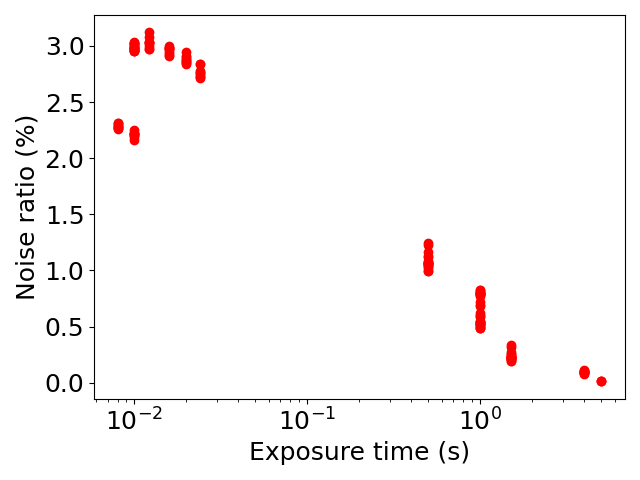}
    \caption{Number of Up–Down noise detections as a function of exposure time for AFC1 images acquired between October 24 and November 10, 2024. The number of noise pixels decreases with increasing exposure time.}
    \label{fig:updown_duration}
\end{figure}
We next investigated the removal of this noise. Affected pixels can be corrected by replacing their values through interpolation from surrounding pixels. Since the noise tends to occur at specific DN values, the effectiveness of the correction can be quantitatively evaluated by comparing histograms before and after processing.\\

When this method is applied to dark images, the number of Up–Down noise pixels is reduced by up to two orders of magnitude. However, there is a risk that real signals, such as stars or impact debris particles, may be incorrectly removed. Thus, careful parameter selection is required when applying this correction.\\

\begin{figure}[htbp]
    \centering
    \includegraphics[width=0.8\linewidth]{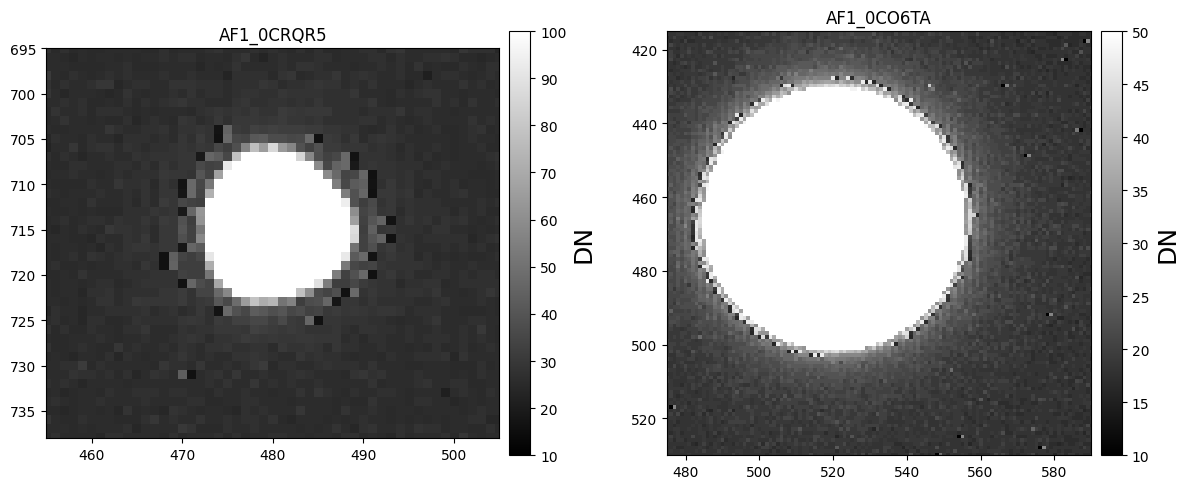}
    \caption{Up–Down noise observed around Deimos (left) and Mars (right). The noise appears aligned along intensity boundaries, with the “Up” pixels located on the brighter side.}
    \label{fig:noise_image}
\end{figure}

In addition, Up–Down noise often appears aligned along the boundaries of bright objects such as Mars and Deimos (Fig. \ref{fig:noise_image}). In such cases, the noise is difficult to remove using the above method and must be treated with particular caution.

\begin{figure}[htbp]
    \centering

    \begin{subfigure}{0.8\linewidth}
        \centering
        \includegraphics[width=\linewidth]{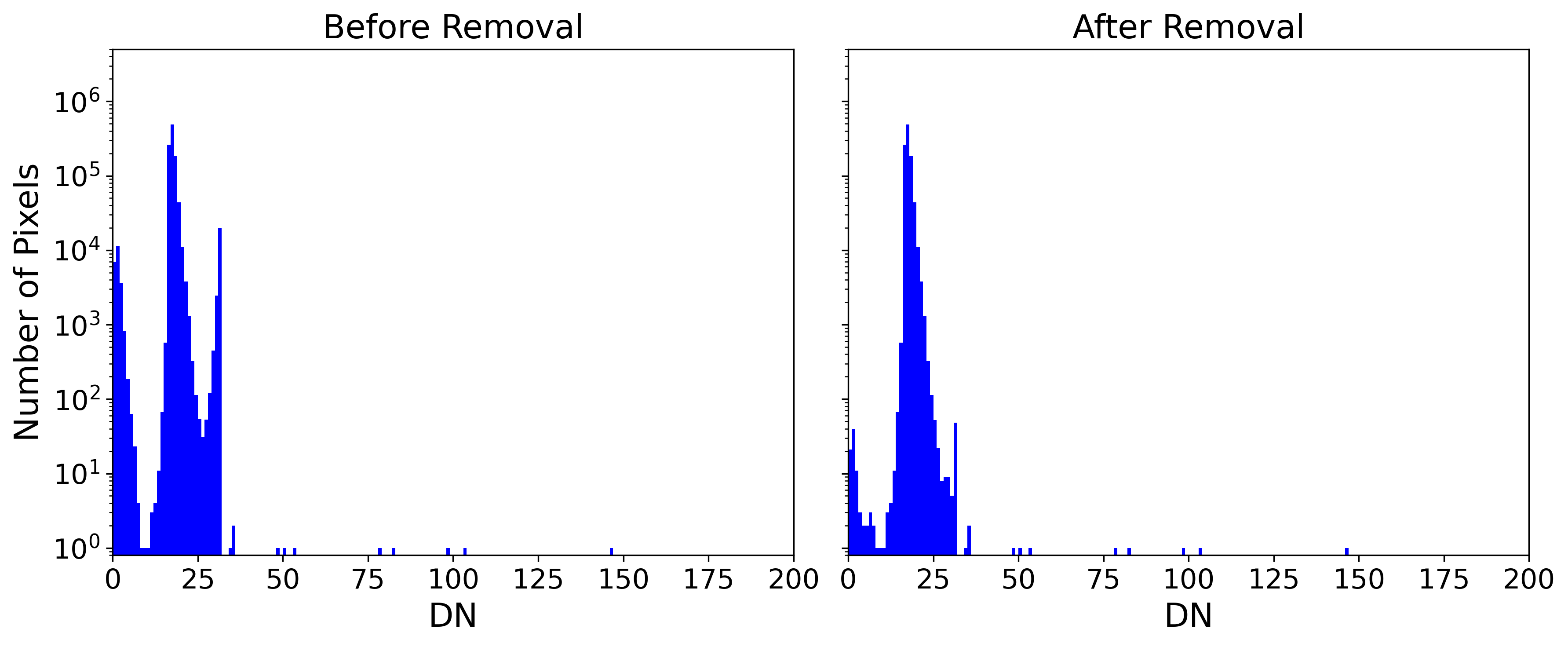}
        \caption{AF1\_01GCQT (exposure time: 0.008 s).}
         \label{fig:noise_dist_short}
    \end{subfigure}

    \vspace{0.5em}

    \begin{subfigure}{0.8\linewidth}
        \centering
        \includegraphics[width=\linewidth]{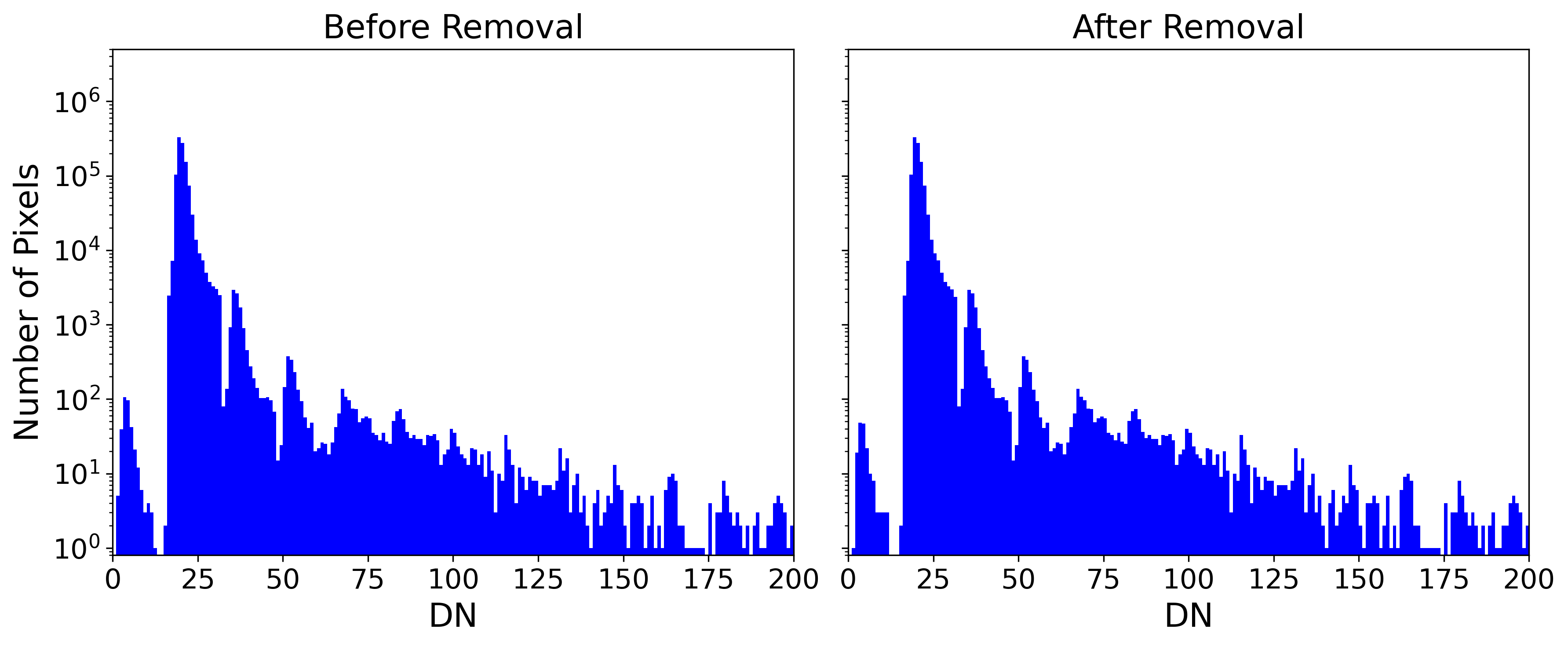}
        \caption{AF1\_01CH6Q (exposure time: 5 s).}
        \label{fig:noise_dist_long}
    \end{subfigure}
    \caption{
    Comparison of the DN distributions before and after removal of the detected
    Up--Down noise. In the short-exposure image, the fraction of noise-affected
    pixels near $\mathrm{DN}=0$ is reduced to below 1\% after removal.
    }
    \label{fig:noise_dist}
\end{figure}

\FloatBarrier
\subsubsection{Ghost pattern}
\label{sec:ghost}
During Hera's Mars flyby, ghost features were identified in a subset of images capturing Mars and its surrounding environment. Particularly prominent ghost signals were observed in six images acquired immediately prior to the spacecraft’s passage near the orbit of Deimos. These images were taken while the field of view was being slewed to track Deimos, at a spacecraft–Mars distance of approximately 25,000 km.\\

A common characteristic among four of these images is that the Martian disk does not cover the center of the field of view. This observational geometry enables clear detection of ghost features near the field center, which are otherwise difficult to identify when superposed on the bright Martian disk. Thus, the present detection can be regarded as a secondary outcome obtained in conjunction with the Deimos tracking observation.\\

\begin{figure}[htbp]
    \centering
    \includegraphics[width=0.8\linewidth]{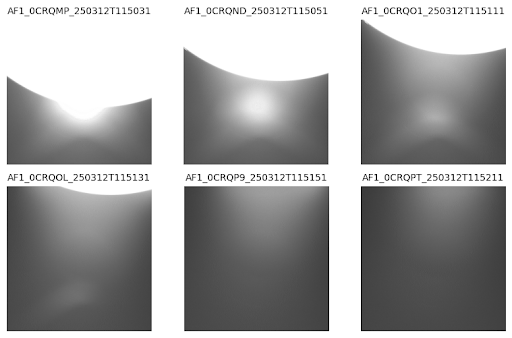}
    \caption{Ghost features observed in AFC1 images during the Mars
flyby. The structures appear near the field center and extend
toward Mars, reaching peak intensities of approximately
$2\%$ of the Martian disk brightness.}
    \label{fig:ghost_image}
\end{figure}

In contrast, the absence of detectable ghost features in other Mars images may be attributed either to their actual absence or to their overlap with the Martian disk, which would hinder identification.
Representative examples of the detected ghost features are shown in
Fig.~\ref{fig:ghost_image}.
The observed ghost features consistently appear as laterally symmetric bright structures near the field center. These features exhibit elongation toward Mars and form a continuous structure connecting to the Martian image. The peak intensity reaches approximately $2\%$ of the brightness of Mars, which is significantly higher than the $\le0.5\%$ level expected from the broad point spread function (PSF).\\

\begin{figure}[htbp]
    \centering

    \begin{subfigure}[t]{0.37\linewidth}
        \centering
        \includegraphics[width=\linewidth]{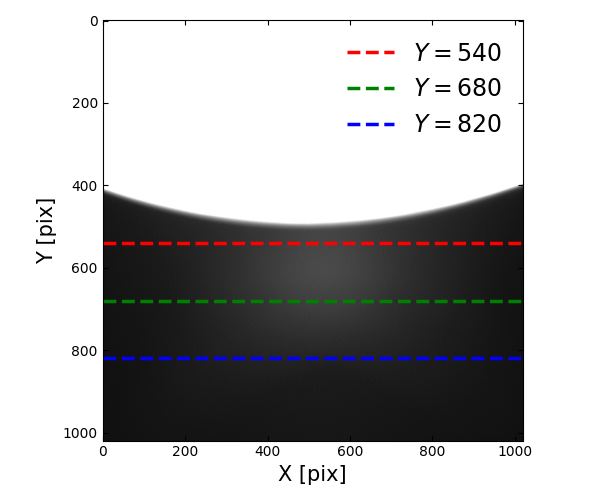}
        \caption{}
        \label{fig:ghost_image2}
    \end{subfigure}
    \hfill
    \begin{subfigure}[t]{0.55\linewidth}
        \centering
        \includegraphics[width=\linewidth]{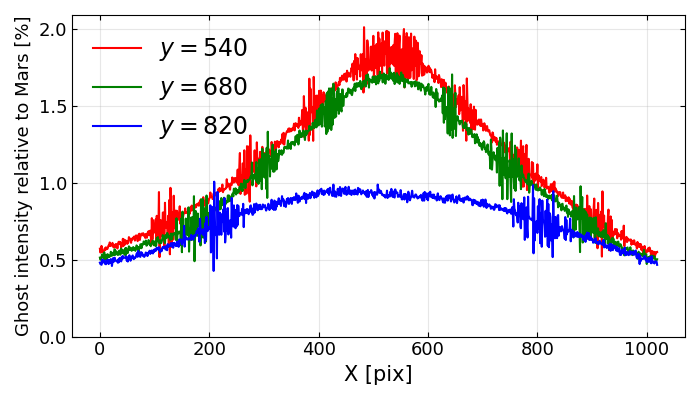}
        \caption{}
        \label{fig:ghost_profiles}
    \end{subfigure}

   \caption{
Spatial variation of the ghost signal.
(a) Ghost image with dashed lines indicating the detector rows used
for profile extraction.
(b) Horizontal profiles expressed relative to the mean Martian disk
brightness. The line colors correspond to those in panel (a).
The variation in profile shape and amplitude demonstrates the
dependence of the ghost structure on detector position.
}
    \label{fig:ghost_characterization}
\end{figure}

As shown in Fig.~\ref{fig:ghost_characterization}, the brightness
distribution is generally unimodal, and cross-sectional profiles in the horizontal direction near the field center can be approximated by a Gaussian function or a distribution with heavier tails. However, this approximation breaks down at larger distances from the center, and a simple two-dimensional Gaussian model is insufficient to reproduce and remove the ghost structure uniformly across the entire field.\\

We quantified the ghost intensity relative to the brightness of the primary Martian disk. The maximum ghost signal was estimated to be approximately $2\%$ of the representative disk brightness, indicating that its contribution is small for most observations. However, constructing a more quantitative model of the ghost morphology and intensity would require dedicated calibration measurements using extended light sources of different angular sizes placed at multiple locations across the FoV. Such measurements would allow the dependence of the ghost signal on source size and field position to be characterized and incorporated into a correction model.\\

Ghost features were identified only in images acquired at close range to Mars with the Martian disk displaced from the center of the field of view. We therefore performed an additional assessment of their potential impact on photometric measurements during the initial observations of Didymos.\\

Across the images in which ghosts were detected, the features occurred at approximately the same detector location despite changes in the position of Mars. We used this region to search for a corresponding signal in an image with a smaller apparent Martian disk. Didymos would subtend approximately $2.23^{\circ}$ at a center-to-spacecraft distance of 20~km. For this comparison, we selected a Mars image with a similar angular diameter of $2.40^{\circ}$.\\

\begin{figure}[htbp]
    \centering
    \begin{subfigure}[t]{0.48\linewidth}
        \centering
        \includegraphics[width=\linewidth]
            {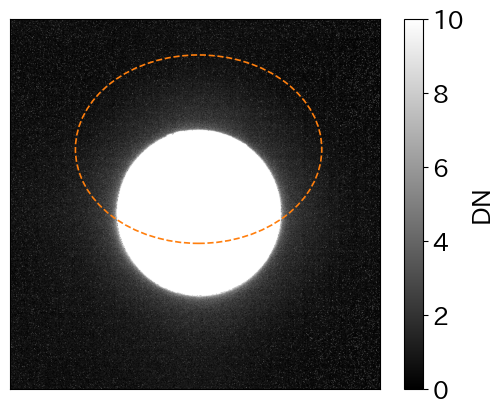}
        \caption{AF1\_0CRCJS}
        \label{fig:ghost_comparison_small}
    \end{subfigure}
    \hfill
    \begin{subfigure}[t]{0.48\linewidth}
        \centering
        \includegraphics[width=\linewidth]
            {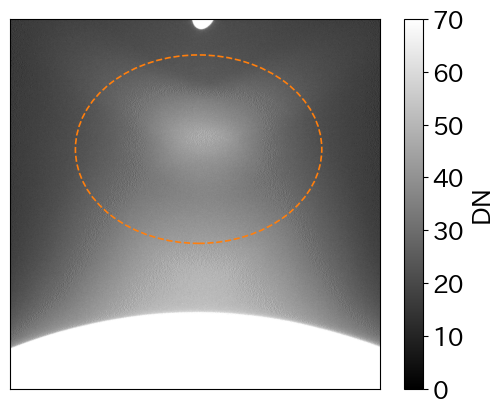}
        \caption{AF1\_0CRRK5}
        \label{fig:ghost_comparison_detected}
    \end{subfigure}

    \caption{
        Assessment of off-disk ghost features in AFC1 images
        acquired during the Mars flyby.
        (a) Mars with an angular diameter of $2.40^{\circ}$,
        comparable to that of Didymos viewed from a
        center-to-spacecraft distance of 20~km
        ($2.23^{\circ}$). (b) A representative image exhibiting a prominent ghost.
        The dashed ellipses indicate the same detector region.
        No clear ghost feature is visible outside the Martian disk within the marked region in (a).}
    \label{fig:ghost_comparison}
\end{figure}

Figure~\ref{fig:ghost_comparison} compares this image with a representative ghost detection. The dashed ellipses mark the same detector region in both panels. In Fig.~\ref{fig:ghost_comparison}(a), the representative Martian disk signal is approximately 1400~DN. The image is displayed over 0--10~DN, corresponding to approximately $0.7\%$ of the disk signal at the upper limit. No discernible ghost signal is detected within the marked region outside the Martian disk. The vertical background variations accompanying the prominent ghost in Fig.~\ref{fig:ghost_comparison}(b) are likewise not apparent.\\

This comparison provides no visual evidence for an off-disk ghost at approximately the $0.3\% = 5DN$ level relative to the disk signal for the sampled source position and an angular size comparable to that of Didymos at 20~km. This is a qualitative assessment rather than a statistically derived upper limit, and it does not constrain ghost contributions superposed on the illuminated disk.

\FloatBarrier
\subsection{Relative photometric accuracy}
\label{sec:assessment}
Based on the above calibration results, we estimate the relative photometric error expected for typical Dimorphos and Didymos observations during the proximity phase of operations. The total error $\delta_{total}$ (\%) can be estimated by the following expression:\\

\begin{equation}
\delta_{\mathrm{total}} =
\sqrt{
\delta_{\mathrm{shot}}^{2} +
\delta_{\mathrm{bias}}^{2} +
\delta_{\mathrm{dark}}^{2} +
\delta_{\mathrm{bPSF}}^{2} +
\delta_{\mathrm{ghost}}^{2}
},
\end{equation}

where $\delta_{shot}$, $\delta_{bias}$, $\delta_{dark}$, $\delta_{bpsf}$, and $\delta_{ghost}$ are shot noise, bias noise, dark noise, noise due to broad PSF, and ghost, respectively. The individual noise components are described below. Shot noise is given by $\delta_{shot} = 1 / \sqrt {DN_{signal} \cdot gain}$. 
Here, gain is the CMOS gain factor, which is 32 $e^-/DN$ in this study. When the mean signal level $DN_{signal}$ is 2000 DN/pix, the shot noise $\delta_{shot}$ is $0.395\%$. This actually dominates the total photometric noise $\delta_{total}$ because the contributions from bias and dark current are much smaller; $\delta_{bias}$ = 0.07 and 0.1 \% and $\delta_{dark}$ = 0.5 (DN/s) $\cdot 0.2 (s) = 0.1 DN = 0.005 \% $. An exposure time of 0.2 s is assumed to yield a signal of 2000 DN for Dimorphos with a reflectance of 0.1, at a heliocentric distance of 1.2 AU and a phase angle of $90^{\circ}$. The broad PSF contributes to the photometric noise through redistribution of incident light beyond the extent of the narrow PSF (e.g., 2 pix of diameter). This contribution is estimated to be $3\%$. Over spatially uniform regions, we expect this redistribution to largely cancel out, whereas near the limb it may produce systematic brightness variations of up to approximately $1\text{-}2\%$. As discussed in Section \ref{sec:ghost}, the ghost contribution is expected to remain below approximately $0.3\%$ of the disk signal for Didymos observations at distances $\geq 20 \mathrm{km}$.\\

In addition, repeated Deimos observations show a photometric reproducibility of approximately $0.24\%$ within a 5-pixel-radius region.\\

Thus, we take $N_{bpsf} = 0.24 \%$ inside an asteroid disk and $N_{bpsf} \leq 2 \%$ near the asteroid limb in this study. Taken all above together, we estimate the AFCs' photometric precision to be $\sim 0.5\%$ over relatively uniform regions of Dimorphos and Didymos and $1-2\%$ for regions near the limb without correction for the broad PSF. 

\FloatBarrier
\section{Detection limit}
\label{sec:detection}

The evaluation of detection limits for faint point sources is an important aspect of the AFC calibration. Debris produced by the DART impact may still be present around the Didymos--Dimorphos system when Hera arrives. Previous dynamical studies suggest that small particles are rapidly removed by solar radiation pressure, whereas fragments $\ge 1$~cm can survive for much longer timescales, depending on their orbital configuration \citep{Rossi2022,Madeira2024}. Detecting such debris can help constrain the processes governing ejecta production and ejection, while searches for additional satellites can further characterize the Didymos system. The detection capability depends on the camera sensitivity and noise characteristics, as well as the photometric properties of the debris and the observing geometry.\\

We evaluated the detection limit using two independent methods. Method~1 uses Johnson $V$ magnitudes from the AAVSO Photometric All-Sky Survey (APASS) catalogue to estimate a limiting magnitude using a model based on the signal-to-noise ratio (SNR), whereas Method~2 uses the Gaia stellar catalogue to estimate a practical detection limit accounting for noise and contamination from neighbouring sources. Each method also estimates the corresponding detectable object size. Because the two methods use different photometric bands and analysis procedures, their limiting magnitudes are not directly interchangeable; their implications for debris detectability are compared below.\

\subsection{Method 1: Limiting Johnson \texorpdfstring{$V$}{V} magnitude using APASS stars}
\label{sec:detection_apass}
In Method~1, we used AFC1 Level~1B \citep{Vincent2026} images of two stellar fields obtained during cruise. The first field, in Canis Major, was observed on 29 October 2024 with exposure times of 0.5, 1.0, and 1.5~s. The second field, centered on the Orion Nebula, was observed on 2 February 2025 with an exposure time of 4.0~s per frame. Images acquired with the same exposure time were aligned on the stellar background and median combined to reduce the influence of cosmic ray hits and hot pixels. The limiting magnitudes reported below refer to these combined images, with exposure times specifying the duration of each constituent frame.\\

Astrometric solutions and stellar identifications were obtained using Tycho Tracker v.12.5.7 \citep{Parrott2020}. The solutions were additionally checked by comparing identified stars and asterisms with the Aladin Sky Atlas. The identified stars were matched to the APASS photometric catalog \citep{Henden2014}, providing catalogue Johnson $V$ magnitudes and measured SNRs. The SNR was calculated as
\begin{equation}
    \mathrm{SNR}
    =
    \frac{f}{\sqrt{n\sigma_{\mathrm{bg}}^{2}+f/G_{\mathrm{a}}}},
    \label{eq:snr_apass}
\end{equation}
where $f$ is the background subtracted flux within the photometric aperture, $n$ is the number of pixels in the aperture, $\sigma_{\mathrm{bg}}$ is the standard deviation of the background, and $G_{\mathrm{a}}$ is the gain in electrons per DN.\\

The relation between catalogue Johnson $V$ magnitude and measured SNR was fitted with a three-parameter exponential function,
\begin{equation}
    V
    =
    V_{0}
    +
    A\exp\left(-\frac{\mathrm{SNR}}{\tau}\right).
    \label{eq:vmag_snr_apass}
\end{equation}
The limiting magnitude was evaluated from this fit at $\mathrm{SNR}=5$. The resulting limiting Johnson $V$ magnitudes were $10.96\pm0.36$, $11.32\pm0.22$, $11.77\pm0.11$, and $12.79\pm0.17$ for exposure times of 0.5, 1.0, 1.5, and 4.0~s, respectively. The uncertainties were obtained by propagating the uncertainties of the fitted parameters. Visual inspection of the faintest detected stars supported these estimates. The derived limiting magnitudes were also consistent, within $1\sigma$, with a linear detector response.\\

These SNR based estimates provide an independent assessment of AFC sensitivity. However, these estimates should not be interpreted as having the same detection probability as the conservative Gaia-based limit, because Method 2 explicitly evaluates the agreement between expected and measured brightness in the presence of local contamination, whereas Method 1 adopts an SNR threshold in median-combined images. Differences in photometric band, exposure time, and image combination must also be considered when comparing the two results.\\

\subsection{Method 2: Detection assessment using Gaia stars}
\label{sec:detection_gaia}
In Method~2, the detection limit is evaluated by considering both instrumental sensitivity and the probability of confusion with brighter neighbouring sources. For example, a faint debris particle near a bright star may be difficult to detect because the stellar signal obscures it. In this model, we assess the detectability of debris of a given magnitude by estimating how frequently stars of the same magnitude are obscured by brighter stars in AFC images. Assuming that the sampled stellar positions are representative of the background conditions encountered by debris, we estimate the detectability of an unresolved debris particle from that of stars with comparable expected AFC signals. If the signal at a stellar position or in its surrounding pixels is dominated by a brighter source, a debris particle with comparable brightness at that position would likewise be difficult to distinguish.\\

The same argument applies when the expected signal is obscured by noise rather than by a bright star. If the noise at a given position is comparable to or greater than the expected debris signal, the particle may be indistinguishable from the background. The resulting detection probability therefore depends on both signal strength and local background starfield.\\

Based on this approach, we compared the expected brightness of each catalogue star with the measured signal at and around its predicted position. Measurements significantly brighter than the expected stellar signal were treated as being affected by noise or contamination from neighbouring sources. We then evaluated the fraction of sources whose measured brightness agreed with the expected signal as a function of catalogue magnitude, using this fraction as a proxy for the detection probability of debris with comparable brightness.\\

\begin{figure}[htbp]
    \centering
    \includegraphics[width=0.48\linewidth]{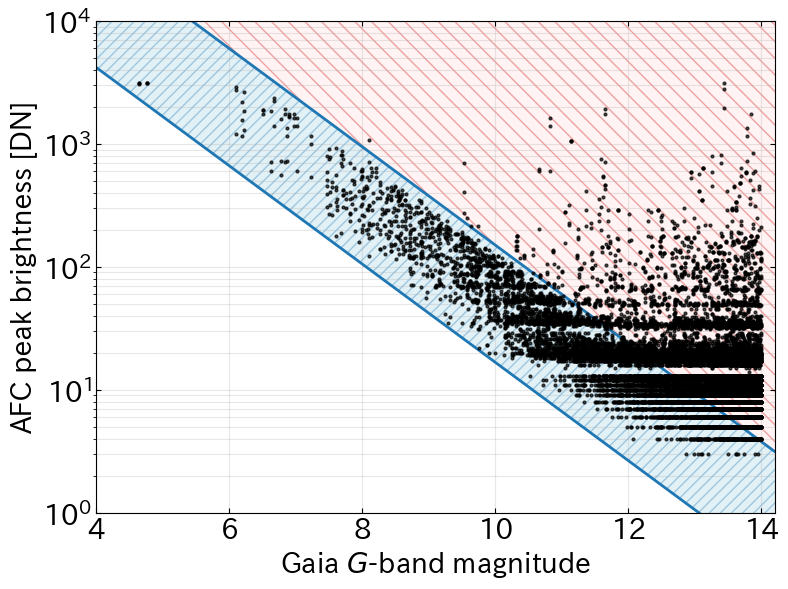}
    \hfill
    \includegraphics[width=0.48\linewidth]{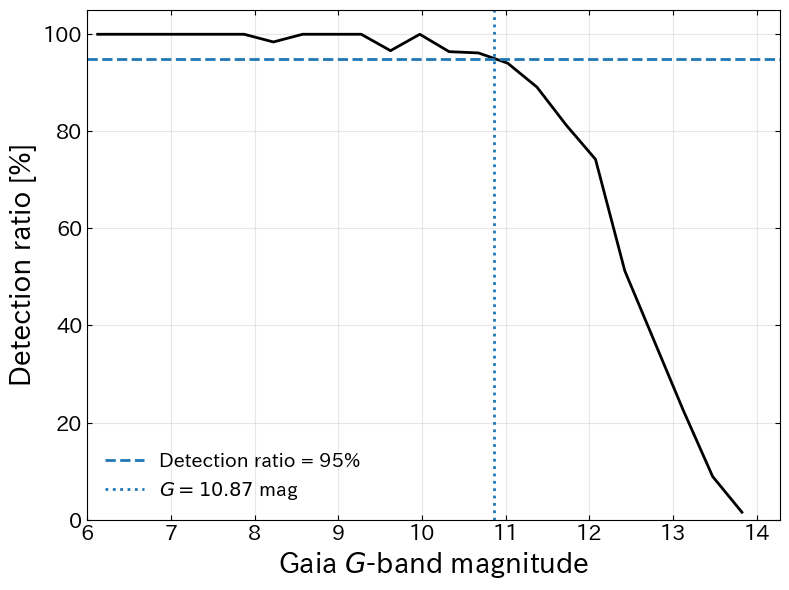}
    \caption{(a) Relationship between the logarithm of AFC peak brightness in images with an exposure time of 5~s and Gaia $G$-band magnitude. The blue region indicates measurements consistent with the expected stellar brightness, whereas the red region indicates measurements affected by noise or contamination from neighbouring stars, resulting in artificially enhanced brightness. (b) Detection rate as a function of Gaia $G$-band magnitude, using an agreement criterion of $\pm 0.5$~mag between measured and predicted brightness.}
    \label{fig:detection_limit}
\end{figure}

Figure~\ref{fig:detection_limit}(a) shows the relationship between Gaia $G$-band magnitude and the AFC peak brightness measured in images with an exposure time of 5~s. The blue region indicates measurements consistent with the expected stellar brightness, whereas the red region indicates measurements affected by noise or contamination from neighbouring sources. Signals significantly brighter than expected are classified as contaminated measurements rather than reliable detections of the target star.\\

Figure~\ref{fig:detection_limit}(b) presents the detection rate for stars whose measured brightness agrees with the predicted brightness within $\pm 0.5$~mag. This rate is close to $100\%$ for bright stars and decreases toward fainter magnitudes. At $G=10$, approximately $99\%$ of the positionally matched sources have measured AFC peak brightnesses that agree with the expected values to within 0.5~mag. This fraction decreases toward fainter magnitudes as noise and contamination become more significant.\\

Sources near $G=13$ are strongly affected by noise and source confusion, whereas sources brighter than approximately $G=10$ can be identified with high reliability. This limit is brighter than that obtained with Method~1, possibly because neighbouring stars make faint sources harder to distinguish. We therefore adopt $G\simeq 10$ as a conservative practical detection limit under the present observational conditions. This limit characterizes reliable identification in the analyzed stellar fields and is distinct from a limiting magnitude defined solely by an SNR threshold.\\

\FloatBarrier
\subsection{Detectable debris size}
\label{sec:detection_size}

We converted the limiting magnitudes obtained with both methods into detectable debris sizes during Hera's approach to the Didymos--Dimorphos system using a common photometric relation. Debris was assumed to have the same optical properties as Didymos, with a nominal phase angle of $100^\circ$ and a heliocentric distance of 1.2~au.\\

We used Didymos as a photometric reference and scaled its brightness according to the ratio of scattering cross sectional areas and the inverse square dependence on distance. The limiting magnitude and corresponding detectable diameter are related by
\begin{equation}
    H_{\mathrm{lim}}
    =
    H_{\mathrm{didy}}(1,1,\alpha)
    +
    5\log_{10}\left(D_{\mathrm{sun}}D_{\mathrm{Hera}}\right)
    -
    5\log_{10}\left(\frac{d_{\mathrm{lim}}}{d_{\mathrm{didy}}}\right),
    \label{eq:debris_magnitude}
\end{equation}
or, equivalently,
\begin{equation}
    d_{\mathrm{lim}}
    =
    d_{\mathrm{didy}}
    D_{\mathrm{sun}}D_{\mathrm{Hera}}
    10^{[H_{\mathrm{didy}}(1,1,\alpha)-H_{\mathrm{lim}}]/5}.
    \label{eq:debris_diameter}
\end{equation}
Here, $H_{\mathrm{lim}}$ denotes the apparent limiting magnitude, rather than an absolute magnitude, and $H_{\mathrm{didy}}(1,1,\alpha)$ is the reduced magnitude of Didymos at phase angle $\alpha$. The quantities $D_{\mathrm{sun}}$ and $D_{\mathrm{Hera}}$ are the numerical values of the Sun--particle and spacecraft--particle distances in au, respectively, while $d_{\mathrm{lim}}$ and $d_{\mathrm{didy}}$ are expressed in the same units. The magnitude quantities must refer to a consistent photometric band.\\

This relation provides a common framework for interpreting the limiting Johnson $V$ magnitudes from Method~1 and the practical Gaia $G$-band limit from Method~2. For a consistent choice of photometric band, phase function, and albedo, scaling the brightness relative to Didymos is equivalent to converting an absolute magnitude into a diameter. Differences between the resulting size estimates therefore reflect the adopted limiting magnitudes, photometric assumptions, and observing geometries.\\

For Method~1, we adopted the Didymos $H$--$G$ phase-function parameter $G=0.18\pm0.04$ \citep{Rozitis2024} and its $V$-band geometric albedo $p_V=0.15\pm0.01$ \citep{Hasselmann2024}, following \citet{Bowell1989,Bertini2012,Bertini2015,Bertini2026}. Here, $G$ is the phase-function slope parameter and is distinct from the Gaia $G$-band magnitude. At a spacecraft--Didymos distance of 1000~km, the observing geometries were evaluated using 100,000 virtual objects distributed throughout the Didymos Hill sphere, assumed to have a radius of approximately 85~km. The minimum limiting diameter among the simulated objects was reported, representing the most favourable geometry sampled rather than uniform detectability throughout the Hill sphere. At a spacecraft--Didymos distance of 10~km, the hypothetical objects were instead placed at the position of Didymos. For exposure times from 0.5 to 4.0~s, the resulting limiting diameters were approximately 0.8--0.4~m at 1000~km and  0.9--0.4~cm at 10~km.\\

For Method~2, we used an approximate reduced magnitude of 21.5 for Didymos at a phase angle of $100^\circ$ \citep{Hasselmann2024}. Combining this reference brightness with the practical limiting magnitude of approximately 10 gives an order-of-magnitude estimate of a detectable diameter of about 1~m at a spacecraft--particle distance of roughly 1000~km. Because the empirical stellar limit is expressed in Gaia $G$, this estimate remains approximate unless the adopted Didymos reference photometry is converted to the same band.\\

\begin{figure}[htbp]
    \centering
    \includegraphics[width=0.8\linewidth]{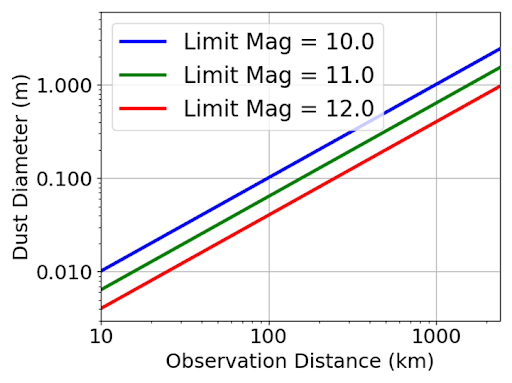}
    \caption{Estimated detectable debris diameter as a function of spacecraft--particle distance for assumed limiting magnitudes of 10--12, adopting a Didymos reduced magnitude of 21.5 at a phase angle of $100^\circ$ and a heliocentric distance of 1.2~au.}
    \label{fig:detection_limit_dust}
\end{figure}

Despite their different analysis procedures, the two methods support meter-scale detectability at approach distances of order 1000~km and centimetre-scale detectability during close observations, under the adopted assumptions. Figure~\ref{fig:detection_limit_dust} illustrates the dependence on spacecraft--particle distance and limiting magnitude using the fixed Didymos reference brightness described above.\\

\newpage
\FloatBarrier
\section{Conclusions}
\label{sec:conclusion} 
In this study, we performed in-flight calibration of the Asteroid Framing Camera (AFC) onboard the ESA Hera spacecraft using observations acquired during the first six months of cruise, from October 2024 to March 2025. We analyzed bias and dark frames, Earth–Moon observations, stellar fields, standard-star observations, and Mars flyby data. These datasets allowed us to evaluate the detector stability, linearity, point spread function, geometric calibration, image artifacts, and practical detection limits under actual in-flight conditions.\\

The in-flight calibration results strongly suggest that AFCs can acquire images with high enough accuracy during the upcoming proximity observation phase. The specific calibration results are summarized as follows.\\

1) The detector bias was found to be stable over the analyzed period, with median levels of approximately 17 DN for AFC1 and 16.5 DN for AFC2. The bias pattern remained stable over the analyzed period, with standard deviations across time and pixel position of 0.7 and 1.0~DN for AFC1 and AFC2, respectively.\\

2) The mean dark-current rates were 0.5 and 0.4~DN~s$^{-1}$ for AFC1 and AFC2, respectively, with corresponding standard deviations of 0.5 and 0.6~DN~s$^{-1}$. For exposure times shorter than 0.2~s, the mean dark-signal contribution was below 0.1~DN and thus negligible for both cameras. The measured detector response was consistent with a linear relationship between signal and exposure time for non-saturated pixels over the tested exposure-time range of 0.436–5.103 ms.\\

3) The point spread function was characterized using both stellar and Mars observations. The narrow PSF derived from stellar images had a compact width of approximately 0.4–0.6 pixels in Gaussian sigma, corresponding to a FWHM of about 0.9–1.4 pixels. Mars observations revealed an extended halo component around the planetary limb, which was modeled using a multi-Gaussian broad PSF. These results provide the basis for correcting or evaluating scattered-light effects in future observations.\\

4) Geometric calibration was performed using stellar fields and SPICE-based predicted star positions. By optimizing the effective focal length, principal point, and distortion parameters, the residuals between observed and predicted stellar positions were reduced to approximately 0.3 pixels for both AFC1 and AFC2. This confirms that the AFC geometric performance is sufficient for high-precision imaging and navigation support during the Hera mission.\\

5) We also identified several detector artifacts that can affect faint-source detection, including persistent hot pixels, Up–Down pattern noise, and ghost signals observed during the Mars flyby. The Up–Down noise was found to be significant mainly in low-signal regions, while ghost features associated with bright extended targets reached intensities of up to approximately $2\%$ of the Mars brightness. Characterizing these effects is important for avoiding false detections and for improving the reliability of faint-object analysis.\\

Based on these calibration results, we obtained the photometric accuracy expected for Dimorphos observations with 2000 DN/pix to be  $\sim 0.5\%$ over relatively uniform regions of Dimorphos and Didymos and 1–2 $\%$ for regions near the limb without correction for the broad PSF. \\

Finally, using longest exposure (5 s) star field images and the Gaia star catalogue, we evaluated the detection limit for point sources, such as impact debris around the Didymos-Dimorphos system. At this exposure time, sources brighter than approximately 10th magnitude can be detected at a confidence level of $99\%$, whereas fainter sources are increasingly affected by noise. By converting this magnitude limit into an equivalent debris size, we estimate that meter-scale particles can be detected at 1000 km from the Didymos-Dimorphos system at 1.21 AU of heliocentric distance, and that sub-meter-scale particles may become detectable when multiple images are acquired. Debris particles ~1 cm in diameter, which is the minimum size that may survive in orbits around Didymos, are detectable from 10 km.\\

Overall, the in-flight calibration confirms that the AFC imaging performance required for Hera’s planned observations has been maintained after launch. The updated calibration parameters and characterization of detector artifacts provide a reliable basis for future scientific imaging, navigation support, and the assessment of possible debris hazards during Hera’s approach to the Didymos–Dimorphos system.

\newpage
\section*{Acknowledgements}
We thank the ESA Hera mission operations, flight dynamics, and SPICE teams for their support of spacecraft operations and the acquisition of the calibration observations used in this study. We are particularly grateful to Alfredo Escalante López for his work on the AFC geometric calibration and SPICE kernels, and to Pablo Munoz, Sylvain Lodiot, and their colleagues for their efforts in enabling the Deimos flyby observations. We also thank Çağlayan Gürbüz for his important contributions to scheduling the AFC observations. \\
I. Bertini, B. Frulio, and M. Mallardo thank the Italian Space Agency (ASI) for the financial support provided with the Agreements 2022-8-HH.0 and 2022-8-HH.1-2025.

\newpage
\appendix
\section{Appendix}
\subsection{Additional details of the geometric calibration}
This appendix provides details of the geometric calibration model and parameter estimation procedure described in Section~\ref{sec:geometric}. We used star-field images acquired on  October 24, 2024.\\

Before measuring stellar centroids, we aligned the predicted star positions using only translation and rotation and defined a $7 \times 7$ pixel search window around each aligned position. We fitted a two-dimensional Gaussian to the stellar signal within each window and adopted its center as the measured star position. Because the stellar profiles had characteristic widths of approximately one pixel, detections with fitted widths exceeding 5 pixels were rejected as spurious. These accounted for less than $1\%$ of all detections.\\

The geometric calibration was based on differences between the measured and predicted star positions after this selection. The positional residuals in the detector $x$ and $y$ directions were combined into a single residual vector, and the focal length,  translational offsets, rotation angle, and distortion coefficients were estimated jointly.\\

Parameter estimation was performed using the \texttt{least\_squares} routine in SciPy, with lower and upper bounds imposed on each parameter. A soft-L1 loss function was adopted to reduce the influence of large residuals, with a scale parameter of 6.0 pixels. The convergence tolerances \texttt{ftol}, \texttt{xtol}, and \texttt{gtol} were all set to $10^{-13}$. The resulting calibration parameters and positional residuals are presented in Section~\ref{sec:geometric}.

\newpage
\bibliographystyle{plainnat}
\bibliography{references}

\end{document}